\documentclass[a4paper,11pt]{article}

\usepackage{jheppub}
\usepackage{physics}
\usepackage{slashed}
\usepackage{booktabs}
\usepackage{bm}
\usepackage{float}

\newcommand{\PL}{P_L}
\newcommand{\PR}{P_R}

\usepackage{xcolor}
\definecolor{nicered}{rgb}{0.7,0.1,0.1}
\definecolor{nicegreen}{rgb}{0.1,0.5,0.1}
\definecolor{violet}{rgb}{0.7,0.3,0.3}
\definecolor{rhodamine}{rgb}{0.9,0,0.58}

\newcommand{\Btun}{\widetilde{\mathcal{B}}^{(\text{untag})}}
\newcommand{\Btpipi}{\widetilde{\mathcal{B}}_{\pi\pi}}
\newcommand{\Btpipiun}{\widetilde{\mathcal{B}}_{\pi\pi}^{(\text{untag)}}}

\allowdisplaybreaks

\title{Perfectly analyzed $B_s\to\tau^+\tau^-$}

\author[a]{Zachary Polonsky,}
\emailAdd{zachary.polonsky@psi.ch}
\affiliation[a]{PSI Center for Neutron and Muon Sciences, 5232 Villigen PSI, Switzerland}

\author[b]{Aleks Smolkovič}
\emailAdd{aleks.smolkovic@ijs.si}
\affiliation[b]{Jo\v zef Stefan Institute, Jamova 39, 1000  Ljubljana, Slovenia}

\abstract{
Rare leptonic $B$-meson decays provide some of the most stringent tests of the Standard Model and cleanest probes of New Physics. Motivated by the exciting prospects of future colliders, we investigate the full spin-dependence of the $B_s\to\tau^+\tau^-$ decay to disentangle the scalar and pseudoscalar decay amplitudes and probe their interference. Leveraging the perfect spin-analyzing properties of the $\tau^\pm\to\pi^\pm\nu$ decay mode, we construct novel time-integrated, spin-sensitive observables, several of which require only minimal kinematic reconstruction. We compare the sensitivities of these observables with that of the untagged time-integrated rate, the inclusive $C\!P$ asymmetry, and the effective lifetime, showing that they could probe otherwise unreachable regions of parameter space, including those for which all three conventional observables take their Standard Model values.
}

\begin{document}
\maketitle

\section{Introduction}

Flavor-changing neutral-current processes are both excellent precision tests of the weak interaction and also highly sensitive probes of New Physics (NP), due to their loop and GIM suppression in the Standard Model (SM). Among them, rare leptonic $B$-meson decays are particularly attractive due to the excellent theoretical control of the relevant input parameters~\cite{FlavourLatticeAveragingGroupFLAG:2024oxs,HeavyFlavorAveragingGroupHFLAV:2024ctg,Bobeth:1999mk,Bobeth:2013tba,Bobeth:2013uxa}. The $B_s\to \mu \mu$ mode has so far received by far the most attention, and remarkable experimental progress has been made by the ATLAS, CMS, and LHCb collaborations~\cite{LHCb:2021vsc,ATLAS:2018cur,CMS:2019bbr,CMS:2022mgd,LHCb:2026oio}. Recently, the LHCb collaboration reported the world's best measurements of the branching ratio and the effective lifetime of $B_s\to \mu \mu$, while also providing the first single-experiment evidence of $B^0\to \mu \mu$~\cite{LHCb:2026oio}.

As the muonic modes continue to provide stringent tests of the SM and beyond, their tauonic counterparts remain both underexplored and increasingly more interesting for several reasons. Within the SM, leptonic $B$ decays are helicity suppressed, and hence the tauonic modes are relatively enhanced by $m_\tau^2/m_\mu^2$, potentially offering signal samples with substantially larger statistics. Moreover, theoretical considerations related to the hierarchy problem and the SM flavor puzzle motivate NP scenarios featuring preferential couplings to third-generation fermions~\cite{Bordone:2017bld, Capdevila:2017iqn, Buttazzo:2017ixm, Greljo:2018tuh, Cornella:2021sby, Davighi:2023iks, Davighi:2023evx, Allwicher:2023shc, Greljo:2023bix, Antusch:2023shi}. Additional motivation for such scenarios comes from the experimental hints of deviations from the SM in $B\to K\nu\bar{\nu}$ and $R_{D^{(*)}}$~\cite{Belle-II:2023esi,HeavyFlavorAveragingGroupHFLAV:2024ctg,BaBar:2012obs,BaBar:2013mob,Belle:2015qfa,Belle:2016dyj,Belle:2017ilt,LHCb:2023uiv,LHCb:2023zxo,LHCb:2024jll,Belle-II:2025yjp}. In this context, the $B_s\to\tau^+\tau^-$ decay, involving three third-generation fermions in the underlying quark-level transition, may exhibit sizable NP effects.

Despite these compelling theoretical motivations, the experimental study of $B_s\to\tau^+\tau^-$ has so far been particularly challenging. The SM predicts a branching ratio of order $10^{-6}$~\cite{Bobeth:2013uxa,Beneke:2019slt, Huang:2023nli}, while an LHCb search sets an upper limit of $6.8\times10^{-3}$ at 95\% confidence level, assuming no contribution from $B^0\to\tau^+\tau^-$~\cite{LHCb:2017myy}. Unlike muons, taus decay within the detector, with the accompanying neutrinos escaping detection and complicating the kinematic reconstruction. However, the unprecedented numbers of produced heavy-flavored hadrons and the clean experimental environment anticipated at the Future Circular Collider (FCC-ee) operating at the $Z$ pole~\cite{FCC:2018byv,FCC:2025lpp} offer exciting prospects for the study of rare tauonic $B$-meson decays~\cite{Kamenik:2017ghi, Li:2020bvr, Allwicher:2025bub}. In addition, the very difficulties associated with the $\tau$ decays could be turned into an advantage, as the parity-violating nature of the weak interactions governing them allows access to spin information that is experimentally inaccessible in conventional measurements of the muonic modes. The $\tau$ decay products have been used, for example, to measure the $\tau$ polarization in $\bar B\to D^*\tau^-\bar\nu_\tau$~\cite{Belle:2017ilt}, to probe the $C\!P$ structure of the Higgs--tau coupling in $h\to\tau^+\tau^-$~\cite{ATLAS:2022akr,CMS:2026hvv}, to measure transverse spin correlations in $e^+e^-\to\tau^+\tau^-$ at the $Z$ pole~\cite{ALEPH:1997wux}, and to constrain the $\tau$ weak and electric dipole moments~\cite{ALEPH:2002kbp, Belle:2021ybo}. These spin-sensitive observables have been used to constrain effects from NP coupled to taus, see e.g.~Refs.~\cite{Gonzalez-Sprinberg:2000lzf, Efrati:2015eaa, Blanke:2019qrx, Bahl:2022yrs, Kosnik:2025srw, Kosnik:2026cfq}.

In this work, we explore the possibility of using the spin information available in hadronic $\tau$ decays to characterize the $B_s\to\tau^+\tau^-$ decay. In Section~\ref{sec:spinDepententBstautau}, we investigate the full spin-dependence of the $B_s\to\tau^+\tau^-$ decay in the presence of generic heavy NP parameterized by the weak effective Hamiltonian, taking into account $B_s$ mixing effects. In Section~\ref{sec:pipi} we leverage the perfect spin-analyzing properties of $\tau^\pm\to\pi^\pm\nu$ to construct a set of novel observables in exclusive and partially inclusive $\tau$ decay modes, which together are capable of largely characterizing the underlying decay amplitudes. We also discuss the main potential sources of experimental reconstruction difficulties for each observable. In Section~\ref{sec:complementarity} we study the expected statistical uncertainties of these observables, and demonstrate their complementarity and potential capability of accessing information which is unreachable with only spin-independent observables. We conclude in Section~\ref{sec:conclusions}.

\section{Spin-dependent $B_s\to\tau^+\tau^-$ decay}
\label{sec:spinDepententBstautau}

In this section we first derive the time- and spin-dependent decay rates of $B_s \to \tau^+ \tau^-$ in the presence of heavy NP parameterized by the weak effective Hamiltonian, then introduce the standard time-integrated and spin-summed observables (see also Ref.~\cite{Chankowski:2004tb}).
We use the following convention for the weak effective Hamiltonian~\cite{BUCHALLA1999309,Buchalla:1995vs, Buras:2013uqa}
\begin{equation}
 {\cal H}_{\rm eff}=-\frac{G_F\alpha}{\sqrt{2}\,\pi}
 V_{tb} V_{ts}^*
 \sum_{i=10,S,P}\left(C_i{\cal O}_i+C_i'{\cal O}_i'\right)
 +{\rm h.c.},
 \label{eq:heff}
\end{equation}
where $C_i$ are Wilson coefficients encoding short-distance physics, and the operators are defined as
\begin{align}
 {\cal O}_{10}&=(\bar s\gamma_\mu\PL b)(\bar\tau\gamma^\mu\gamma_5\tau),
 &{\cal O}_{10}'&=(\bar s\gamma_\mu\PR b)(\bar\tau\gamma^\mu\gamma_5\tau),
 \nonumber\\
 {\cal O}_{S}&=m_b(\bar s\PR b)(\bar\tau\tau),
 &{\cal O}_{S}'&=m_b(\bar s\PL b)(\bar\tau\tau),
 \nonumber\\
 {\cal O}_{P}&=m_b(\bar s\PR b)(\bar\tau\gamma_5\tau),
 &{\cal O}_{P}'&=m_b(\bar s\PL b)(\bar\tau\gamma_5\tau)\,,
 \label{eq:operators}
\end{align}
where $P_{L,R}=(1\mp \gamma_5)/2$. We parameterize the hadronic matrix elements via
\begin{equation}
 \langle0|\bar s\gamma^\mu\gamma_5 b|\bar B_s(p)\rangle
 =if_{B_s}p^\mu,
 \qquad
 \langle0|\bar s\gamma_5 b|\bar B_s(p)\rangle
 =-if_{B_s}\frac{m_{B_s}^2}{m_b+m_s} \,,
 \label{eq:hadronic-matrix-elements}
\end{equation}
while the scalar, vector, and tensor matrix elements vanish by the parity conservation of QCD and Lorentz covariance. Here, $f_{B_s}$ is the $B_s$-meson decay constant, which has been computed to percent-level precision on the lattice~\cite{FlavourLatticeAveragingGroupFLAG:2024oxs}. For convenience, we define the following quantities:
\begin{equation}\begin{split}
 \mathcal N
 &=\frac{G_F\alpha\,m_\tau f_{B_s}}{\sqrt{2}\pi}
   V_{tb}V_{ts}^*C_{10}^{\mathrm{SM}},\\[0.5em]
 P&=\frac{C_{10}-C_{10}'}{C_{10}^{\mathrm{SM}}}
   +\frac{m_{B_s}^2}{2m_\tau}\frac{m_b}{m_b+m_s}
    \frac{C_P-C_P'}{C_{10}^{\mathrm{SM}}},\\[0.5em]
 S&=\beta_\tau\frac{m_{B_s}^2}{2m_\tau}\frac{m_b}{m_b+m_s}
    \frac{C_S-C_S'}{C_{10}^{\mathrm{SM}}}\,,
 \label{eq:convenience}
\end{split}\end{equation}
where $\beta_\tau=(1-4m_\tau^2/m_{B_s}^2)^{1/2}$ is the $\tau^\pm$ boost in the $\bar B_s$ rest frame and $C_{10}^{\text{SM}}$ is the SM value of $C_{10}$ and is known to NNLO in QCD and NLO in electroweak interactions~\cite{InamiLim,Bobeth:1999mk,Bobeth:2013tba}. In the SM, $P=1$ and $S=0$, but in general NP extensions, $P$ and $S$ can be complex. We define
\begin{equation}
    P = |P|e^{i\varphi_P}\,,\qquad
    S = |S|e^{i\varphi_S}\,,
\end{equation}
and introduce the phase combinations
\begin{equation}
 \theta_P=2\varphi_P-\phi_s^{\mathrm{NP}}\,,\quad
 \theta_S=2\varphi_S-\phi_s^{\mathrm{NP}}\,,\quad
 \theta_{SP}=\varphi_S+\varphi_P-\phi_s^{\mathrm{NP}}\,,\quad
 \delta_{SP}=\varphi_S-\varphi_P\,,
 \label{eq:pipi-mixing-phases}
\end{equation}
where a potential NP phase entering $B_s-\bar B_s$ mixing, $\phi_s^{\text{NP}}$, is defined in Appendix~\ref{app:mixing}. Analytic computations of amplitudes and rates were performed using \texttt{FeynCalc}~\cite{MERTIG1991345,Shtabovenko:2016sxi,Shtabovenko:2020gxv,Shtabovenko:2023idz} and \texttt{FORM}~\cite{Vermaseren:2000nd}. We give a table of parametric inputs that are used for numerical computations in Table~\ref{tab:sm-inputs}.

\begin{table}[t]
    \centering
    \caption{List of inputs used for numerical calculations throughout this work along with corresponding references. We use $C_{10}$ at the renormalization scale $\mu_b= 4.2~\mathrm{GeV}$ from Ref.~\cite{Blake:2016olu}, neglecting the tiny scale uncertainties, and we take the most precise lattice average of $f_{B_s}$ in Ref.~\cite{FlavourLatticeAveragingGroupFLAG:2024oxs}, which corresponds to $N_f=2+1+1$.}
    \label{tab:sm-inputs}
    \begin{tabular}{lll}
        \toprule
        Input & Value & Reference \\
        \midrule
        $m_{B_s}$ & $5.36691(11)\,\mathrm{GeV}$ & \cite{ParticleDataGroup:2026mpi} \\
        $m_\tau$ & $1.77693(9)\,\mathrm{GeV}$ & \cite{ParticleDataGroup:2026mpi} \\
        $m_\pi$ & $139.57039(17)\,\mathrm{MeV}$ & \cite{ParticleDataGroup:2026mpi} \\
        $\Delta M_s$ & $17.766(6)\times 10^{12}$ s$^{-1}$ & \cite{HeavyFlavorAveragingGroupHFLAV:2024ctg} \\
        $\Delta\Gamma_s$ & $77.6(3.4)\times 10^9$ s$^{-1}$ & \cite{ParticleDataGroup:2026mpi} \\
        $\Gamma_s$ & $66.00(24)\times 10^{10}$ s$^{-1}$ & \cite{HeavyFlavorAveragingGroupHFLAV:2024ctg}\\
        $f_{B_s}$ & $230.3(1.3)\,\mathrm{MeV}$ & \cite{FlavourLatticeAveragingGroupFLAG:2024oxs} \\
        $|V_{cb}|$ & $(42.32\pm0.30)\times10^{-3}$ & \cite{Fael:2026xaz} \\
        $|V_{tb}V_{ts}^*/V_{cb}|$ & $0.9820(4)$ & \cite{UTfit:2022hsi} \\
        $\alpha^{-1} (M_Z)$ & $127.941(21) $ & \cite{Fanchiotti:1992tu,Erler:1998sy,Erler:2017knj,Davier:2019can,Keshavarzi:2019abf,Chetyrkin:1996cf,Sturm:2013uka,Cirigliano:2026ios,Ce:2022eix,Erler:2023hyi,Conigli:2025qvh} \\
        $G_F$ & $1.1663785(6)\times10^{-5}\,\mathrm{GeV}^{-2}$ & \cite{ParticleDataGroup:2026mpi} \\
        $C_{10}^\mathrm{SM}(\mu_b)$ & $-4.193(33)$ & \cite{Bobeth:1999mk,Bobeth:2013tba,Bobeth:2013uxa,Blake:2016olu} \\
        \bottomrule
    \end{tabular}
\end{table}

\subsection{Spin-dependent decay rates}

In experiments where the spin of a long-lived charged particle is studied, the choice of spin quantization axis is fixed by the experiment and the spin projections along that axis are measured. The short lifetime of the $\tau$ prevents a similar analysis, and its spin must be accessed indirectly from its subsequent decays. As such, we are first interested in the probabilities of finding the $\tau^\pm$ pair in a given spin state along an arbitrary set of quantization axes. We denote the $\tau^\pm$ spin quantization axes in their respective rest frames by $\hat{\mathbf{n}}_\pm$, so that
\begin{equation}
\frac{\boldsymbol{\sigma}\cdot\hat{\mathbf n}_\pm}{2} \ket{m_{\hat{\mathbf{n}}_\pm}}
=m_{\hat{\mathbf{n}}_\pm}\ket{m_{\hat{\mathbf{n}}_\pm}}\,,
\end{equation}
where $\boldsymbol{\sigma}$ is the vector of Pauli matrices, $\ket{m_{\hat{\mathbf{n}}_\pm}}$ are normalized spin eigenstates, and $m_{\hat{\mathbf{n}}_\pm}\in\{1/2, -1/2\}$ are physical spin projections along the chosen axes. We define the polarization vectors of the chosen spin eigenstates as
\begin{equation}
\bm{s}_\pm=\bra{m_{\hat{\mathbf{n}}_\pm}}\boldsymbol{\sigma}\ket{m_{\hat{\mathbf{n}}_\pm}} =2m_{\hat{\mathbf{n}}_\pm}\hat{\mathbf{n}}_\pm\,,
\end{equation}
so that the vectors $\bm{s}_\pm$ encode both the choice of spin quantization axes and the corresponding spin projections, which together uniquely specify the spin states onto which we project.
Our coordinates are such that the $\tau^-$ momentum in the $B_s$ rest frame is along the $+\hat{\mathbf{z}}$ direction, and the $\tau^+$ momentum is along $-\hat{\mathbf{z}}$.
We define the longitudinal and transverse parts of the polarization vectors with respect to this axis as
\begin{equation}
    s_\pm^\parallel = \hat{\mathbf{z}}\cdot \bm{s}_\pm\,,\qquad
    \bm{s}_\pm^\perp = \bm{s}_\pm - s_\pm^\parallel\,\hat{\mathbf{z}}\,,
\end{equation}
respectively. The polarization vectors, $\bm{s}_\pm$ can be embedded into four-vectors satisfying $p_{\tau^\pm}\cdot s_\pm = 0$~\cite{Tsai:1976}, where $p_{\tau^\pm}$ is the momentum of the $\tau^\pm$. In the respective $\tau^\pm$ rest frames (denoted with a star), the spin four-vectors are given by
\begin{equation}
    s_\pm^{\ast\mu} = \begin{pmatrix}
        0\\
        \bm{s}_\pm
    \end{pmatrix}\,.
\end{equation}
The spin four-vectors can then be used in the projector $P(s)=(1+\gamma_5 \slashed{s})/2$ and inserted in amplitudes to obtain spin-dependent rates. Along with the spin-dependence in the $B_s\to\tau^+\tau^-$ decay, we must take into account $B_s-\bar{B}_s$ meson mixing which induces time-dependence into the decay. We discuss our meson mixing conventions in more detail in Appendix~\ref{app:mixing}.

We compute the time-dependent decay rate of a fixed initially-produced flavor denoted by $\zeta=+1$ for an initial $\bar B_s$ and $\zeta=-1$ for an initial $B_s$ into a $\tau^+\tau^-$ pair, preserving the full spin information of the final states,
\begin{equation}
    \frac{\Gamma^{(\zeta)}_{\bm{s}_\pm}(t)}{\Gamma_0} = \frac{e^{-\Gamma_s t}}{4}\Big[\mathcal{I}_{\bm{s}_\pm}\cosh\frac{\Delta\Gamma_s t}{2} + \mathcal{A}_{\bm{s}_\pm}\sinh\frac{\Delta\Gamma_s t}{2} - \zeta\mathcal{C}_{\bm{s}_\pm}\cos(\Delta M_s t) - \zeta\mathcal{S}_{\bm{s}_\pm}\sin(\Delta M_s t)\Big]\,,
 \label{eq:tautau-spin-dependent-rate}
\end{equation}
where
\begin{equation}
    \Gamma_0 = \Gamma(\bar B_s\to\tau^-\tau^+) = \frac{m_{B_s}\beta_\tau}{8\pi}|\mathcal{N}|^2(|P|^2 + |S|^2)\,,
\end{equation}
is the spin-summed rate at $t=0$. The spin-dependent coefficients are
\begin{equation}
 \begin{split}
 \mathcal I_{\bm{s}_\pm}
 &=C_0(\bm{s}_\pm)-\frac{|P|^2-|S|^2}{|P|^2+|S|^2}C_{\perp}^c(\bm{s}_\pm)
   +\frac{2|P||S|\sin\delta_{SP}}{|P|^2+|S|^2}C_{\perp}^s(\bm{s}_\pm),\\[0.5em]
 \mathcal A_{\bm{s}_\pm}
 &=\frac{|P|^2\cos\theta_P-|S|^2\cos\theta_S}{|P|^2+|S|^2}C_0(\bm{s}_\pm)
   -\frac{|P|^2\cos\theta_P+|S|^2\cos\theta_S}{|P|^2+|S|^2}C_{\perp}^c(\bm{s}_\pm)\\
 &+\frac{2|P||S|\sin\theta_{SP}}{|P|^2+|S|^2}C_{\perp}^s(\bm{s}_\pm),\\[0.5em]
 \mathcal C_{\bm{s}_\pm}
 &=\frac{2|P||S|\cos\delta_{SP}}{|P|^2+|S|^2}B_{\parallel}(\bm{s}_\pm),\\[0.5em]
 \mathcal S_{\bm{s}_\pm}
 &=\frac{|P|^2\sin\theta_P-|S|^2\sin\theta_S}{|P|^2+|S|^2}C_0(\bm{s}_\pm)
   -\frac{|P|^2\sin\theta_P+|S|^2\sin\theta_S}{|P|^2+|S|^2}C_{\perp}^c(\bm{s}_\pm)\\
 &-\frac{2|P||S|\cos\theta_{SP}}{|P|^2+|S|^2}C_{\perp}^s(\bm{s}_\pm),
 \end{split}
 \label{eq:tautau-spin-coefficients}
\end{equation}
where the dependence of the decay rate on the chosen spin states is expressed in terms of the following functions of their polarization vectors:
\begin{equation}
\begin{aligned}
 C_0(\bm{s}_\pm)&=1-s_-^\parallel s_+^\parallel,
 & B_{\parallel}(\bm{s}_\pm)&=s_-^\parallel-s_+^\parallel,\\[0.5em]
 C_{\perp}^{c}(\bm{s}_\pm)&=\bm{s}_-^\perp\cdot\bm{s}_+^\perp,
 & C_{\perp}^{s}(\bm{s}_\pm)&=\hat{\mathbf z}\cdot(\bm{s}_-^\perp\times\bm{s}_+^\perp)\,.
 \label{eq:tautau-polarization-vectors}
 \end{aligned}
\end{equation}
The function $C_0$ contains the spin-independent contribution and the longitudinal spin-correlation structures, $B_{\parallel}$ is associated with the individual longitudinal polarizations, and $C_{\perp}^{c}$ and $C_{\perp}^{s}$ are associated with the symmetric and antisymmetric transverse spin correlations, respectively. Note that the functions in Eq.~\eqref{eq:tautau-polarization-vectors} are only determined by the spin states onto which we project the two taus, while their coefficients in Eq.~\eqref{eq:tautau-spin-coefficients} determine the probabilities of finding the $\tau^\pm$ pair in the corresponding spin state, depending on the effective Hamiltonian in Eq.~\eqref{eq:heff}. By projecting onto different spin states specified by the polarization vectors $\bm{s}_\pm$ we can therefore extract different combinations $P$ and $S$ determined by Eq.~\eqref{eq:tautau-spin-coefficients}.

If we choose each tau's flight direction in the $B_s$ rest frame as its spin quantization axis, i.e.~$\hat{\mathbf{n}}_\pm =
\mp\hat{\mathbf{z}}$, the spin eigenstates $\ket{m_{\hat{\mathbf{n}}_\pm}} = \ket{m_{\mp\hat{\mathbf{z}}}}$ are helicity eigenstates, and we recover the helicity basis commonly used for $B_s\to\mu^+\mu^-$, see e.g.~Ref.~\cite{Buras:2013uqa}.
Since the two taus are emitted back-to-back, angular momentum conservation requires opposite spin projections onto the common $\hat{\mathbf{z}}$ axis. This restricts the decay amplitude to the equal-helicity configurations $LL$ and $RR$, where $L$ and $R$ denote the negative and positive helicities, respectively. Introducing $\eta_L=+1$ and $\eta_R=-1$, the spin projections along the respective quantization axes are $m_{\hat{\mathbf{n}}_+}=m_{\hat{\mathbf{n}}_-}=-\eta_\lambda/2$. Using $\bm{s}_\pm=2m_{\hat{\mathbf{n}}_\pm}\hat{\mathbf{n}}_\pm$, the longitudinal components of the corresponding polarization vectors are given by $(s_-^\parallel,s_+^\parallel)=(-\eta_\lambda,\eta_\lambda)$,
while their transverse components vanish, thus, $C_0=2$,
$B_\parallel=-2\eta_\lambda$, and $C_\perp^c=C_\perp^s=0$. Substituting these values into Eq.~\eqref{eq:tautau-spin-coefficients} gives $\mathcal I_{\bm{s}_\pm}=2$ and the normalized helicity coefficients

\begin{equation}
 \begin{aligned}
 \frac{\mathcal A_{\bm{s}_\pm}}{2}
 &=\mathcal A_{\Delta\Gamma}^{\tau\tau}
 =\frac{|P|^2\cos\theta_P-|S|^2\cos\theta_S}{|P|^2+|S|^2},\\[0.5em]
 \frac{\mathcal C_{\bm{s}_\pm}}{2}
 &=\mathcal C_{\tau\tau}^{\lambda}
 =-\eta_\lambda\frac{2|P||S|\cos\delta_{SP}}{|P|^2+|S|^2},\\[0.5em]
 \frac{\mathcal S_{\bm{s}_\pm}}{2}
 &=\mathcal S_{\tau\tau}
 =\frac{|P|^2\sin\theta_P-|S|^2\sin\theta_S}{|P|^2+|S|^2}\,,
 \end{aligned}
 \label{eq:tautau-helicity-coefficients}
\end{equation}
where we introduced analogous coefficients to those commonly used in the $B_s\to\mu^+\mu^-$ decay for convenience~\cite{Buras:2013uqa}. However, we stress that the helicity basis corresponds to only one particular choice of spin quantization axes, probing the probabilities of the two allowed helicity configurations. The full spin information is contained in the more general expressions of Eq.~\eqref{eq:tautau-spin-coefficients}, and we will discuss how to leverage this information in Section~\ref{sec:pipi}.

\subsection{Time-integrated and spin-summed observables}
In the case where we do not probe the $\tau^\pm$ spins, we sum Eq.~\eqref{eq:tautau-spin-dependent-rate} over each polarization for a fixed pair of quantization axes, $\hat{\mathbf{n}}_\pm$. The terms linear in either spin and the spin correlations in Eq.~\eqref{eq:tautau-spin-coefficients} cancel in the sum. We then find the time-dependent, spin-summed rate
\begin{equation}
\begin{split}
 \Gamma^{(\zeta)}(t)& \left.=\sum_{m_{\mathbf{\hat{n}}_\pm}\in\{+1/2,-1/2\}}\Gamma_{\bm{s}_\pm}^{(\zeta)}(t) \right|_{\mathbf{s}_\pm = 2 m_{\mathbf{\hat{n}}_\pm} \mathbf{\hat{n}}_\pm } \\
 &=\Gamma_0 e^{-\Gamma_s t}\left[\cosh\frac{\Delta\Gamma_s t}{2}+\mathcal A_{\Delta\Gamma}^{\tau\tau}\sinh\frac{\Delta\Gamma_s t}{2}-\zeta\,\mathcal S_{\tau\tau}\sin(\Delta M_s t)\right]\,,
 \label{eq:tautau-spin-summed-rate}
\end{split}
\end{equation}
given in terms of the helicity-basis coefficients already defined in Eq.~\eqref{eq:tautau-helicity-coefficients}.

Measuring a fully time-dependent decay rate such as in Eq.~\eqref{eq:tautau-spin-summed-rate} requires high-precision secondary vertex reconstruction, particularly for resolving oscillations, which is challenging for the $B_s\to\tau^+\tau^-$ decay. We therefore will be interested in time-integrated quantities throughout this work. Additionally, since our primary motivation is for studies at FCC-ee, we use the time-integration formalism for incoherently-produced $B_s$ mesons (i.e.~the ``hadron collider'' formalism of Refs.~\cite{Descotes-Genon:2011rgs,Descotes-Genon:2015hea, Descotes-Genon:2020tnz}, which is also applicable at the $Z$-pole -- see Ref.~\cite{BaBar:1998yfb} for the coherently-produced or ``$B$-factory'' formalism). Then, the time-integrated rate for a fixed flavor denoted by $\zeta$ produced at $t=0$ is given by
\begin{equation}
    \widetilde{\mathcal{B}}^{(\zeta)} =
    \int_0^\infty\!\mathrm dt\,\Gamma^{(\zeta)}(t)
 =\frac{\Gamma_0}{\Gamma_s(1 - y_s^2)}\left[
 1 + y_s\mathcal{A}_{\Delta\Gamma}^{\tau\tau} - \zeta\kappa_s x_s\mathcal{S}_{\tau\tau}
 \right]\,,
\end{equation}
where $\kappa_s=(1-y_s^2)/(1+x_s^2)$. Summing over $\zeta$ gives the total untagged, time-integrated and spin-summed rate
\begin{equation}
 \Btun
 =\sum_{\zeta=\pm 1}\widetilde{\mathcal B}^{(\zeta)}
 =\frac{2\Gamma_0}{\Gamma_s(1-y_s^2)}\bigl(1+y_s\mathcal A_{\Delta\Gamma}^{\tau\tau}\bigr).
 \label{eq:tautau-untagged-branching}
\end{equation}
Note that Eq.~\eqref{eq:tautau-untagged-branching} gives the total rate including both $B_s$ and $\bar{B}_s$ produced at $t=0$. For a sample with equal numbers of $B_s$ and $\bar{B}_s$ mesons at production, the time-integrated rate per produced meson (i.e. the ``experimental'' branching ratio in Ref.~\cite{DeBruyn:2012wj}) is $\Btun/2$.

If flavor tagging is available, the difference between the integrated rates gives the time-integrated $C\!P$ asymmetry
\begin{equation}
 A_{C\!P}
 =\frac{1}{\Btun}\sum_{\zeta=\pm 1}\zeta\,\widetilde{\mathcal{B}}^{(\zeta)}
 =-\frac{x_s\kappa_s\,\mathcal S_{\tau\tau}}
         {1+y_s\mathcal A_{\Delta\Gamma}^{\tau\tau}}\,.
 \label{eq:tautau-integrated-cp}
\end{equation}
Finally, we can define the effective lifetime as the first moment of the untagged decay-time distribution~\cite{DeBruyn:2012wk}
\begin{equation}
 \tau_{\tau\tau}\equiv
 \langle t\rangle_t=\frac{1}{\Btun}\int_0^\infty\!\mathrm dt\,t\,
   \bigl[\Gamma^{(+1)}(t)+\Gamma^{(-1)}(t)\bigr]
 =\frac{1+y_s^2+2y_s\mathcal A_{\Delta\Gamma}^{\tau\tau}}
        {\Gamma_s(1-y_s^2)(1+y_s\mathcal A_{\Delta\Gamma}^{\tau\tau})} \,,
 \label{eq:tautau-effective-lifetime}
\end{equation}
which requires reconstruction of the $B_s$ proper decay time. Here, we have denoted the moment with respect to the time-dependent decay rate integrated over time as $\langle\boldsymbol{\cdot}\rangle_t$. The effective lifetime probes $\mathcal A_{\Delta\Gamma}^{\tau\tau}$ through the width difference and reduces to $1/\Gamma_H$ in the SM. We comment that, despite requiring secondary vertex reconstruction, the effective lifetime only probes the exponentially decaying part of Eq.~\eqref{eq:tautau-spin-summed-rate} as evident by its dependence on $\mathcal{A}_{\Delta\Gamma}^{\tau\tau}$ only. This requires far less resolution than extracting oscillating part of Eq.~\eqref{eq:tautau-spin-summed-rate}, making the effective lifetime more experimentally feasible as compared to a full time-dependent analysis.

\section{Observables in spin-analyzed $B_s\to \tau^+\tau^-$ }
\label{sec:pipi}

While gaining direct access to the $\tau^\pm$ spins is experimentally unfeasible due to their short lifetimes, one can instead utilize the chiral nature of the weak interactions involved in their decays to access the spin information indirectly (see e.g.~Refs.~\cite{Tsai:1976,BERNABEU1994168,Bernabeu:1994wh,Bernabeu:2007rr,Bernabeu:2008ii,HAGIWARA1990198,ALEMANY19923,Gogniat:2025eom} for the extensive literature on the spin-analyzing ability of semi-hadronic $\tau$ decays).

Consider the $\tau^- \to \pi^- \nu$ decay in the $\tau$ rest frame. Since the decay products are emitted back-to-back, the pion has spin zero, and the neutrino has negative helicity in the massless limit, angular momentum conservation implies that only the $\tau^-$ spin projection $+1/2$ along the pion momentum contributes to the decay amplitude. By a similar argument for the $\tau^+\to \pi^+ \bar{\nu}$ decay only the spin projection $-1/2$ along the pion momentum contributes. The (normalized) pion momenta in the $\tau$ rest frames, $\hat{\mathbf p}_{\pi^\pm}^\ast$, thus provide natural choices of spin quantization axes,
\begin{equation}
    \hat{\mathbf{n}}_\pm = \hat{\mathbf p}_{\pi^\pm}^\ast\,,
\end{equation}
as only the spin projections
\begin{equation}
    m_{\hat{\mathbf{n}}_\pm} = \mp 1/2 \,
\end{equation}
contribute to the respective $\tau$ decay amplitudes. The corresponding polarization vectors are then given by
\begin{equation}
    \bm{s}_\pm = 2 m_{\hat{\mathbf{n}}_\pm} \hat{\mathbf{n}}_\pm = \mp \hat{\mathbf p}_{\pi^\pm}^\ast\,.
\end{equation}
Contrary to a direct spin measurement, where the spin quantization axes are fixed and the spin projections vary between events, here the contributing spin projections are fixed while the quantization axes vary according to the pion emission directions. The spin information is thus encoded in the angular distribution of the pions, and the pion acts as a perfect spin analyzer.

\begin{figure}[t]
 \centering
 \includegraphics[width=0.99\textwidth]{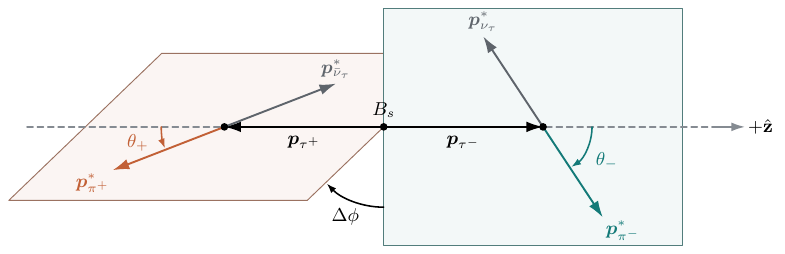}
 \caption{Coordinate conventions used in this work. The $\tau^-$ momentum in the $B_s$ or $\bar{B}_s$ rest frame defines the $+\mathbf{\hat{z}}$ direction. The starred momenta are evaluated in the respective $\tau$ rest frames, with $\theta_\pm$ denoting the angle between a pion momentum and its parent $\tau$'s flight direction. The angle between the two decay planes is $\Delta\phi$, measured about $+\mathbf{\hat{z}}$ from the $\pi^-$ transverse momentum to the $\pi^+$ transverse momentum.}
 \label{fig:pipi-coordinates}
\end{figure}

Our coordinate system is such that the $+\hat{\mathbf{z}}$ axis is again aligned along the $\tau^-$ momentum in the $B_s$ rest frame. In each $\tau^\pm$ rest frame, we define $\theta_\pm$ respectively as the polar angle between the pion and the flight direction of its parent $\tau^\pm$ and the azimuthal angles $\phi_\pm$ of the pion momenta are measured with respect to the same transverse axis. The orientation of this axis is arbitrary, and final results only depend on the differences in azimuthal angles of the two pions, i.e. the angle between the decay planes, shown in Figure~\ref{fig:pipi-coordinates}. We then define
\begin{equation}
 c_\pm=\cos\theta_\pm,\qquad
 \Delta\phi=\phi_+ -\phi_-.
 \label{eq:pipi-angles}
\end{equation}
In these coordinates, the orientations of the pion three-momenta in the $\tau^\pm$ rest frames can be given by
\begin{equation}
    \hat{\mathbf{p}}_{\pi^-}^* = \begin{pmatrix}
        \sqrt{1-c_-^2} \\
        0\\
        c_-
    \end{pmatrix}\,,\qquad
    \hat{\mathbf{p}}_{\pi^+}^* = \begin{pmatrix}
        \sqrt{1-c_+^2}\cos\Delta\phi \\
        \sqrt{1-c_+^2}\sin\Delta\phi\\
        -c_+
    \end{pmatrix}\,.
\end{equation}

With the above choice of spin quantization axes, only one intermediate spin configuration contributes to the coherent spin sum in the amplitude of the full decay. In the narrow-width approximation the differential rate then factorizes into the spin-dependent production rate and the corresponding differential branching ratios of the $\tau$ decays with fixed spin projections $m_{\hat{\mathbf{n}}_\pm} = \mp 1/2$, which we leverage in the following discussion.

For a $\tau$ in a specified spin state with polarization vector $\bm{s}_\pm$ the differential branching ratio of $\tau^\pm \to \pi^\pm \nu$ is
\begin{equation}
\frac{d^2\mathcal B_\pi(\mathbf{s}_\pm)}
{dc_\pm\,d\phi_\pm}
=
\frac{\mathcal B_\pi}{4\pi}
\left(1\mp\mathbf{s}_\pm\cdot
\hat{\mathbf p}_{\pi^\pm}^{*}\right)\,,
\end{equation}
where $\mathcal{B}_\pi=10.82(5)\%$~\cite{ParticleDataGroup:2026mpi} is the total $\tau^\pm \to \pi^\pm \nu$ branching ratio. As in our case ${\mp\bm{s}_\pm\cdot\hat{\mathbf p}_{\pi^\pm}^{*}=1}$, we have\footnote{Note that integrating Eq.~\eqref{eq:taupinu-diff-br} gives $2\mathcal{B}_\pi$ due to the fact that this corresponds to summing over initial-state $\tau^\pm$ spins instead of averaging.}
\begin{equation}
    \left.\frac{d^2 \mathcal{B}_\pi (\mathbf s_\pm)}{dc_\pm d\phi_\pm} \right|_{\mathbf s_\pm=\mp\hat{\mathbf p}_{\pi^\pm}^\ast} = \frac{\mathcal{B}_\pi}{2\pi}\,.
    \label{eq:taupinu-diff-br}
\end{equation}
With the perfect spin-analyzing property of the $\tau^\pm\to\pi^\pm\nu$ decay in mind, we turn our attention to the $B_s\to(\tau^+\to\pi^+\bar\nu)(\tau^-\to\pi^-\nu)$ mode, which we denote as the $(\pi\nu)(\pi\nu)$ mode. Combining the differential branching ratios of the two $\tau$ decays with the spin-dependent production rate and integrating over the overall azimuthal orientation, we obtain the time-dependent angular distribution for initially-produced flavor given by $\zeta$
\begin{equation}
\frac{d^3\Gamma_{\pi\pi}^{(\zeta)}(t)}
{dc_-\,dc_+d\Delta \phi}
=
\frac{\mathcal B_\pi^2}{2\pi}
\left.
\Gamma_{\mathbf s_\pm}^{(\zeta)}(t)
\right|_{\mathbf s_\pm=\mp\hat{\mathbf p}_{\pi^\pm}^{*}}\,,
\end{equation}
which, using Eq.~\eqref{eq:tautau-spin-dependent-rate}, is given by
\begin{equation}
\begin{split}
 \frac{1}{\Gamma_{\pi\pi}}\frac{d^3\Gamma_{\pi\pi}^{(\zeta)}(t)}{dc_-dc_+d\Delta\phi}
 &=\frac{e^{-\Gamma_s t}}{8\pi}
 \Bigl[\mathcal I(c_\pm,\Delta\phi)\cosh\frac{\Delta\Gamma_s t}{2}
       +\mathcal A(c_\pm,\Delta\phi)\sinh\frac{\Delta\Gamma_s t}{2}
 \\[0.5em]
 &\qquad\qquad-\zeta\mathcal C(c_\pm,\Delta\phi)\cos(\Delta M_s t)
       -\zeta\mathcal S(c_\pm,\Delta\phi)\sin(\Delta M_s t)\Bigr],
 \label{eq:pipi-time-angular-rate}
\end{split}
\end{equation}
where the normalization is $\Gamma_{\pi\pi}=\Gamma_0\mathcal B_\pi^2$.
The angular coefficients are
\begin{equation}
\begin{split}
 \mathcal I(c_\pm,\Delta\phi)
 &=C_0(c_\pm,\Delta\phi)+\frac{|P|^2-|S|^2}{|P|^2+|S|^2}C_{\perp}^{c}(c_\pm,\Delta\phi)
   -\frac{2|P||S|\sin\delta_{SP}}{|P|^2+|S|^2}C_{\perp}^{s}(c_\pm,\Delta\phi),\\[0.5em]
 \mathcal A(c_\pm,\Delta\phi)
 &=\mathcal A_{\Delta\Gamma}^{\tau\tau}C_0(c_\pm,\Delta\phi)
   +\frac{|P|^2\cos\theta_P+|S|^2\cos\theta_S}{|P|^2+|S|^2}C_{\perp}^{c}(c_\pm,\Delta\phi)\\
 &\quad-\frac{2|P||S|\sin\theta_{SP}}{|P|^2+|S|^2}C_{\perp}^{s}(c_\pm,\Delta\phi),\\[0.5em]
 \mathcal C(c_\pm,\Delta\phi)
 &=-\mathcal C_{\tau\tau}B_{\parallel}(c_\pm,\Delta\phi),\\[0.5em]
 \mathcal S(c_\pm,\Delta\phi)
 &=\mathcal S_{\tau\tau}C_0(c_\pm,\Delta\phi)
   +\frac{|P|^2\sin\theta_P+|S|^2\sin\theta_S}{|P|^2+|S|^2}C_{\perp}^{c}(c_\pm,\Delta\phi)\\
 &\quad+\frac{2|P||S|\cos\theta_{SP}}{|P|^2+|S|^2}C_{\perp}^{s}(c_\pm,\Delta\phi) \,,
 \label{eq:pipi-time-dependent-coefficients}
\end{split}
\end{equation}
where we use $\mathcal A_{\Delta\Gamma}^{\tau\tau}$ and $\mathcal S_{\tau\tau}$ from Eq.~\eqref{eq:tautau-helicity-coefficients} and define
\begin{equation}
 \mathcal{C}_{\tau\tau} = \frac{\mathcal{C}_{\tau\tau}^L - \mathcal{C}_{\tau\tau}^R}{2} = -\frac{2|P||S|\cos\delta_{SP}}{|P|^2 + |S|^2}\,,
\end{equation}
as well as the angular analogues of the spin-dependent functions in Eq.~\eqref{eq:tautau-polarization-vectors}
\begin{equation}
 \begin{aligned}
 C_0(c_\pm,\Delta\phi)&=1-c_-c_+\,,\quad
 &C_{\perp}^{c}(c_\pm,\Delta\phi)&=\sqrt{(1 - c_-^2)(1 - c_+^2)}\cos\Delta\phi\,,\\[0.5em]
 B_{\parallel}(c_\pm,\Delta\phi)&=c_- -c_+\,,
 & C_{\perp}^{s}(c_\pm,\Delta\phi)&=\sqrt{(1 - c_-^2)(1 - c_+^2)}\sin\Delta\phi\,.
 \end{aligned}
 \label{eq:pipi-angular-functions}
\end{equation}
The coefficients in Eq.~\eqref{eq:pipi-time-dependent-coefficients} follow from the corresponding spin coefficients in Eq.~\eqref{eq:tautau-spin-coefficients} under the pion-analyzer substitution introduced above. With our angular conventions, this substitution results in
\begin{equation}
s_\pm^\parallel\to c_\pm,,
\end{equation}
while both transverse spin functions acquire a relative minus sign
\begin{equation}C_\perp^{c,s}(\bm{s}_\pm)
\to -C_\perp^{c,s}(c_\pm,\Delta\phi)\,.
\end{equation}
From Eq.~\eqref{eq:pipi-time-angular-rate}, we find the time-integrated rate
\begin{equation}
    \frac{d^3\Btpipi^{(\zeta)}}{dc_-dc_+d\Delta\phi} = \frac{\Gamma_{\pi\pi}}{8\pi\Gamma_s}\left[\frac{\mathcal{I}(c_\pm,\Delta\phi)+y_s\mathcal{A}(c_\pm,\Delta\phi)}{1 - y_s^2} - \zeta\frac{\mathcal{C}(c_\pm,\Delta\phi) + x_s\mathcal{S}(c_\pm,\Delta\phi)}{1+x_s^2}\right]\,,
    \label{eq:pipi-zeta-Br}
\end{equation}
from which we can define the untagged, time-integrated differential rate and differential $C\!P$ asymmetry
\begin{equation}\begin{split}
    &\frac{d^3\Btpipiun}{dc_-dc_+d\Delta\phi} = \sum_{\zeta=\pm 1}\frac{d^3\Btpipi^{(\zeta)}}{dc_-dc_+d\Delta\phi} = \frac{\Gamma_{\pi\pi}}{4\pi\Gamma_s}\frac{\mathcal{I}(c_\pm,\Delta\phi)+y_s\mathcal{A}(c_\pm,\Delta\phi)}{1 - y_s^2}\,,\\[0.5em]
    &\frac{d^3A_{C\!P}^{\pi\pi}}{dc_-dc_+d\Delta\phi} = \frac{1}{\Btpipiun}\sum_{\zeta=\pm 1}\zeta\frac{d^3\Btpipi^{(\zeta)}}{dc_-dc_+d\Delta\phi} = - \frac{\kappa_s}{8\pi}\frac{\mathcal{C}(c_\pm,\Delta\phi) + x_s\mathcal{S}(c_\pm,\Delta\phi)}{1+y_s\mathcal{A}_{\Delta\Gamma}^{\tau\tau}}\,,
    \label{eq:pipi-angular-observables}
\end{split}\end{equation}
where
\begin{equation}
    \Btpipiun = \int dc_- dc_+d\Delta\phi\frac{d^3\Btpipiun}{dc_-dc_+d\Delta\phi} = \Btun \mathcal{B}_{\pi}^2\,,
\end{equation}
is the total untagged $(\pi\nu)(\pi\nu)$ time-integrated rate including both $B_s$ and $\bar B_s$. Performing a similar angular integration for the differential $C\!P$ asymmetry, we recover exactly the total $C\!P$ asymmetry in Eq.~\eqref{eq:tautau-integrated-cp}
\begin{equation}
    A_{C\!P}^{\pi\pi} = \int dc_- dc_+d\Delta\phi\frac{d^3A_{C\!P}^{\pi\pi}}{dc_-dc_+d\Delta\phi} = A_{C\!P}\,,
\end{equation}
due to the overall normalization by $\Btpipiun$ in Eq.~\eqref{eq:pipi-angular-observables}.

\subsection{Exclusive-mode observables}\label{sec:exclusive-observables}

The $(\pi\nu)(\pi\nu)$ mode-specific time-integrated rate and $C\!P$ asymmetry give redundant information with their inclusive counterparts due to the fact that the angular integration removes all terms in Eq.~\eqref{eq:pipi-angular-observables} aside from the coefficient of $C_0$. In fact, the angular integration of the observables in Eq.~\eqref{eq:pipi-angular-observables} is equivalent to spin-summation in the inclusive observables. In this section, we introduce several additional exclusive $(\pi\nu)(\pi\nu)$ mode observables which access the remaining angular functions appearing in Eq.~\eqref{eq:pipi-time-dependent-coefficients}.

To this end, we define the moment of a quantity $w$ for a fixed initially-produced $B_s$ meson flavor
\begin{equation}
 \left\langle w\right\rangle_{\pi\pi}^{(\zeta)}
 =\int dc_-dc_+d\Delta\phi\,
 \frac{ d^3\Btpipi^{(\zeta)}}{dc_-dc_+ d\Delta\phi}w(c_-,c_+,\Delta\phi)\,.
\end{equation}
Summing the two flavors and dividing by their combined time-integrated rate gives the normalized untagged moment
\begin{equation}
 \left\langle w\right\rangle_{\pi\pi}
 =\frac{1}{\Btpipiun}\sum_{\zeta=\pm1}\left\langle w\right\rangle_{\pi\pi}^{(\zeta)}\,.
 \label{eq:pipi-general-untagged-moment}
\end{equation}
Additionally, with flavor tagging, we can form the difference of the flavor-specific moments,
\begin{equation}
 \left[w\right]_{\pi\pi}
 =\frac{1}{\Btpipiun}\sum_{\zeta=\pm1}\zeta\left\langle w\right\rangle_{\pi\pi}^{(\zeta)}
 =\int dc_-dc_+d\Delta\phi\,
 \frac{d^3 A_{C\!P}^{\pi\pi}}
            {dc_-dc_+d\Delta\phi}w(c_-,c_+,\Delta\phi)\,,
 \label{eq:pipi-general-moment-asymm}
\end{equation}
which we will refer to the moment asymmetry of $w$.

Ideally, we would like to utilize the orthogonality of the angular functions in Eq.~\eqref{eq:pipi-angular-functions} in order to directly compute the moments and moment asymmetries of the functions themselves
\begin{equation}\begin{split}
    &\left[B_\parallel(c_\pm,\Delta\phi)\right]_{\pi\pi} = \frac{2\kappa_s}{3}\,\frac{\mathcal{C}_{\tau\tau}}{1 + y_s\mathcal{A}_{\Delta\Gamma}^{\tau\tau}}\,,\\[0.5em]
    &\left\langle C_\perp^c(c_\pm,\Delta\phi)\right\rangle_{\pi\pi} = \frac{2}{9}\,\frac{a_P|P|^2 - a_S|S|^2}{(|P|^2 + |S|^2)(1 + y_s\mathcal{A}_{\Delta\Gamma}^{\tau\tau})}\,,\\[0.5em]
    &\left[C_\perp^c(c_\pm,\Delta\phi)\right]_{\pi\pi} = -\frac{2x_s\kappa_s}{9}\,\frac{|P|^2\sin\theta_P + |S|^2\sin\theta_S}{(|P|^2 + |S|^2)(1 + y_s\mathcal{A}_{\Delta\Gamma}^{\tau\tau})}\,,\\[0.5em]
    &\left\langle C_\perp^s(c_\pm,\Delta\phi)\right\rangle_{\pi\pi} = -\frac{4}{9}\frac{|P||S|(\sin\delta_{SP} + y_s\sin\theta_{SP})}{(|P|^2 + |S|^2)(1 + y_s\mathcal{A}_{\Delta\Gamma}^{\tau\tau})}\,,\\[0.5em]
    &\left[C_\perp^s(c_\pm,\Delta\phi)\right]_{\pi\pi} = -\frac{4x_s\kappa_s}{9}\frac{|P||S|\cos\theta_{SP}}{(|P|^2 + |S|^2)(1 + y_s\mathcal{A}_{\Delta\Gamma}^{\tau\tau})}\,,
    \label{eq:exclusive-angular-moments}
\end{split}\end{equation}
where
\begin{equation}
    a_P = 1 + y_s\cos\theta_P\,,\qquad
    a_S = 1-y_s\cos\theta_S\,.
\end{equation}
The normalized, untagged moment of $B_\parallel$, $\langle B_\parallel\rangle$ vanishes exactly due to the fact that it appears only in $\mathcal{C}(c_\pm,\Delta\phi)$, which contributes to the time-integrated rate in Eq.~\eqref{eq:pipi-zeta-Br} linearly in $\zeta$. A $C\!P$ transformation takes $c_-\leftrightarrow c_+$, $\Delta\phi\to- \Delta\phi$, and $[\boldsymbol{\cdot}]_{\pi\pi} \to -[\boldsymbol{\cdot}]_{\pi\pi}$, from which we see that $[B_\parallel]_{\pi\pi}$, $\langle C_\perp^c\rangle_{\pi\pi}$, and $[C_\perp^s]_{\pi\pi}$ are $C\!P$-even while $[C_\perp^c]_{\pi\pi}$ and $\langle C_\perp^s\rangle_{\pi\pi}$ are $C\!P$-odd.

The moments and moment asymmetries in Eq~\eqref{eq:exclusive-angular-moments} along with the inclusive observables $\Btun$, $A_{C\!P}$, and $\tau_{\tau\tau}$ extensively probe the parameter space of the $B_s\to\tau^+\tau^-$ decay. However, the former naively require the full reconstruction of the $\tau^\pm$ rest frames due to the fact that the angular coordinates of the pions are defined in this frame. In the following, we show that the quantities in Eq.~\eqref{eq:exclusive-angular-moments} can be extracted by considering other observables, many of which require less kinematic reconstruction, being either Lorentz-invariant quantities or quantities defined only in the $B_s$ rest frame.

\subsubsection*{Dipion invariant mass ($C_\perp^c$)}

The two charged pion four-momenta form the dipion invariant mass,
\begin{equation}
 m_{\pi\pi}^2=(p_{\pi^-}+p_{\pi^+})^2\,,
 \label{eq:pipi-invariant-mass}
\end{equation}
which, using the angular functions defined in Eq.~\eqref{eq:pipi-angular-functions}, can be expressed as
\begin{equation}
\begin{split}
 m_{\pi\pi}^2={}&2m_\pi^2+2\gamma_\tau^2
 \Bigl\{(1+\beta_\tau^2)
 \bigl[(E_\pi^\ast)^2+(p_\pi^\ast)^2(1-C_0(c_\pm,\Delta\phi))\bigr]
 \\[0.5em]
 &\hspace{2.2cm}+2\beta_\tau E_\pi^\ast p_\pi^\ast(c_-+c_+)\Bigr\}
 -2(p_\pi^\ast)^2C_{\perp}^{c}(c_\pm,\Delta\phi)\,,
 \label{eq:pipi-mass-angular-form}
\end{split}
\end{equation}
where the $\tau^\pm$ boost factor and the $\pi^\pm$ energy and momentum magnitude in the respective $\tau^\pm$ rest frame are
\begin{equation}
 \gamma_\tau=\frac{m_{B_s}}{2m_\tau}\,,\qquad
 E_\pi^\ast=\frac{m_\tau^2+m_\pi^2}{2m_\tau}\,,\qquad
 p_\pi^\ast=|\boldsymbol p_{\pi^\pm}^\ast|=\frac{m_\tau^2-m_\pi^2}{2m_\tau}\,.
 \label{eq:pipi-rest-quantities}
\end{equation}
Examining Eq.~\eqref{eq:pipi-mass-angular-form}, we see that the final term will extract the coefficient of $C_\perp^c$ when inserted into either the angular integrals of a moment or moment asymmetry.

Taking $w=m_{\pi\pi}^2$ in Eq.~\eqref{eq:pipi-general-untagged-moment} gives the mean squared dipion invariant mass
\begin{equation}
 \left\langle m_{\pi\pi}^2\right\rangle_{\pi\pi}
 =\left\langle m_{\pi\pi}^2\right\rangle_\parallel
 -\frac{4(p_\pi^\ast)^2}{9}
 \frac{a_P|P|^2-a_S|S|^2}
      {(|P|^2+|S|^2)(1+y_s\mathcal A_{\Delta\Gamma}^{\tau\tau})}\,,
 \label{eq:dipion-mass-moment}
\end{equation}
where for convenience, we defined the longitudinal component of the moment
\begin{equation}
 \left\langle m_{\pi\pi}^2\right\rangle_\parallel
 =2m_\pi^2+2\gamma_\tau^2(1+\beta_\tau^2)
  \left[(E_\pi^\ast)^2-\frac{(p_\pi^\ast)^2}{9}\right]\,.
  \label{eq:dipion-long-mass-moment}
\end{equation}
We note that, due to the two-body nature of the $B_s\to\tau^+\tau^-$ and subsequent $\tau^\pm\to\pi^\pm\nu$ decays, Eq.~\eqref{eq:dipion-long-mass-moment} only depends on the masses of the involved particles.

Performing an analogous calculation for the $m_{\pi\pi}^2$ moment asymmetry, we find
\begin{equation}
 \left[m_{\pi\pi}^2\right]_{\pi\pi}
 =\left\langle m_{\pi\pi}^2\right\rangle_\parallel A_{C\!P}
 +\frac{4(p_\pi^\ast)^2}{9}
 \frac{x_s\kappa_s\bigl(|P|^2\sin\theta_P+|S|^2\sin\theta_S\bigr)}
      {(|P|^2+|S|^2)(1+y_s\mathcal A_{\Delta\Gamma}^{\tau\tau})}\,.
 \label{eq:pipi-mass-moment-asymmetry}
\end{equation}
Like the moment in Eq.~\eqref{eq:dipion-mass-moment}, the moment asymmetry depends on the longitudinal component, Eq.~\eqref{eq:dipion-long-mass-moment}, through the first term on the right-hand side in Eq.~\eqref{eq:pipi-mass-moment-asymmetry}. However, unlike Eq.~\eqref{eq:dipion-mass-moment}, this term is no longer a purely kinematical factor and is limited by the experimental sensitivity of ${A}_{C\!P}$. This factor can be explicitly removed from the moment using the fact that $\left\langle m_{\pi\pi}^2\right\rangle_\parallel$ is independent of the final-state solid angle, i.e.
\begin{equation}
    \left[\left\langle m_{\pi\pi}^2\right\rangle_\parallel\right]_{\pi\pi} = \left\langle m_{\pi\pi}^2\right\rangle_\parallel{A}_{C\!P}\,.
\end{equation}
We can therefore remove this contaminating factor by instead computing the shifted moment asymmetry
\begin{equation}
    \left[\hat{m}_{\pi\pi}^2\right]_{\pi\pi}\equiv \left[m_{\pi\pi}^2 - \left\langle m_{\pi\pi}^2\right\rangle_\parallel\right]_{\pi\pi} = \frac{4(p_\pi^\ast)^2}{9}
\frac{x_s\kappa_s\bigl(|P|^2\sin\theta_P+|S|^2\sin\theta_S\bigr)}
      {(|P|^2+|S|^2)(1+y_s\mathcal A_{\Delta\Gamma}^{\tau\tau})}\,.
 \label{eq:shifted-dipion-mass-asymmetry}
\end{equation}

Here, we emphasize a few important points about the dipion invariant mass moments. First, these observables depend on different linear combinations of $P$ and $S$ than $\Btun$ and ${A}_{C\!P}$, allowing for an explicit determination of $a_P|P|^2$, $a_S|S|^2$, $|P|^2\sin\theta_P$, and $|S|^2\sin\theta_S$ separately when all four observables are combined. Second, the moments in Eqs.~\eqref{eq:dipion-mass-moment} and~\eqref{eq:shifted-dipion-mass-asymmetry} are formed from Lorentz-invariant quantities involving only final-state charged particles and do not require the explicit reconstruction of the $B_s$ or $\tau^\pm$ rest frames.

That said, we observe that, from Eqs.~\eqref{eq:pipi-mass-angular-form} and~\eqref{eq:pipi-angular-functions}, all terms aside from the final term containing $C_\perp^c$ are either constant or depend only on $c_\pm$. We can therefore extract just the $C_\perp^c$ function by defining the optimized dipion mass
\begin{equation}
\begin{aligned}
 \hat{m}_{\pi\pi}^{\prime2} &\equiv \hat{m}_{\pi\pi}^2
 -2\gamma_\tau^2\left[(1+\beta_\tau^2)(p_\pi^*)^2\left(c_-c_++\frac{1}{9}\right)
 +2\beta_\tau E_\pi^*p_\pi^*(c_-+c_+)\right]\\[0.5em]
 &=-2(p_\pi^*)^2 C_\perp^c(c_\pm,\Delta\phi)\,.
\end{aligned}
\label{eq:pipi-optimized-mass}
\end{equation}
Eq.~\eqref{eq:pipi-optimized-mass} is no longer Lorentz-invariant, but can be evaluated in the $B_s$ frame due to the one-to-one correspondence between the pion energy in this frame and the corresponding polar angle
\begin{equation}
    E_{\pi^\pm} = \gamma_\tau(E_\pi^* + \beta_\tau p_\pi^* c_\pm)\,,
    \label{eq:pion-energy}
\end{equation}
or
\begin{equation}
    c_\pm = \frac{E_\pi^\pm-\gamma_\tau E_\pi^*}{\gamma_\tau\beta_\tau p_\pi^*}\,.
\end{equation}
While the moment and moment asymmetry of the shifted dipion mass are exactly those of the optimized quantity, i.e.
\begin{equation}
    \left\langle\hat m^2_{\pi\pi}\right\rangle_{\pi\pi} = \left\langle\hat m^{\prime 2}_{\pi\pi}\right\rangle_{\pi\pi}\,,\qquad\left[\hat m^2_{\pi\pi}\right]_{\pi\pi} = \left[\hat m^{\prime 2}_{\pi\pi}\right]_{\pi\pi}\,,
\end{equation}
we will show in Section~\ref{sec:stat-uncert} that the optimized observable exhibits a significant improvement in its expected statistical uncertainties as opposed to $m_{\pi\pi}^2$ or $\hat m_{\pi\pi}^2$.

\subsubsection*{Pion energy difference ($B_\parallel$)}

We consider again the pion energies in the $B_s$ rest frame given in Eq.~\eqref{eq:pion-energy}, which have previously been considered in the $(\pi\nu)(\pi\nu)$ mode in Ref.~\cite{Chankowski:2004tb}. Taking the difference of the two energies gives exactly $B_\parallel$, i.e.
\begin{equation}
 \Delta E_\pi=E_{\pi^+}-E_{\pi^-}
 =-\gamma_\tau\beta_\tau p_\pi^\ast B_{\parallel}(c_\pm,\Delta\phi)\,.
 \label{eq:pipi-energy-difference}
\end{equation}
As previously discussed, moments of Eq.~\eqref{eq:pipi-energy-difference} will select the $B_{\parallel}$ term in Eq.~\eqref{eq:pipi-angular-observables}, and due to the linear $\zeta$-dependence, only the moment asymmetry will survive after angular integration, giving
\begin{equation}
 \left[\Delta E_\pi\right]_{\pi\pi}
 =-\frac{2\gamma_\tau\beta_\tau p_\pi^\ast}{3}
 \frac{\kappa_s\mathcal C_{\tau\tau}}
      {1+y_s\mathcal A_{\Delta\Gamma}^{\tau\tau}}\,.
 \label{eq:energy-moment-asymmetry}
\end{equation}
We observe that the moment asymmetry of the pion energy difference in Eq.~\eqref{eq:energy-moment-asymmetry} directly probes the time-dependent rate coefficient $\mathcal{C}_{\tau\tau}$, whose analogue in $B_s\to\mu^+\mu^-$, $\mathcal{C}_{\mu\mu}$, is entirely experimentally inaccessible without helicity-tagging of the final-state muons. However, probing $[\Delta E_\pi]_{\pi\pi}$ is likely very experimentally challenging not only due to the fact that it requires flavor-tagging and reconstruction of the $B_s$ rest frame, but also due to its suppression by $\kappa_s\sim 10^{-3}$. 

\subsubsection*{Relative left-right asymmetry ($C_\perp^s$)}

\begin{figure}[t]
 \centering
 \includegraphics[width=0.47\linewidth]{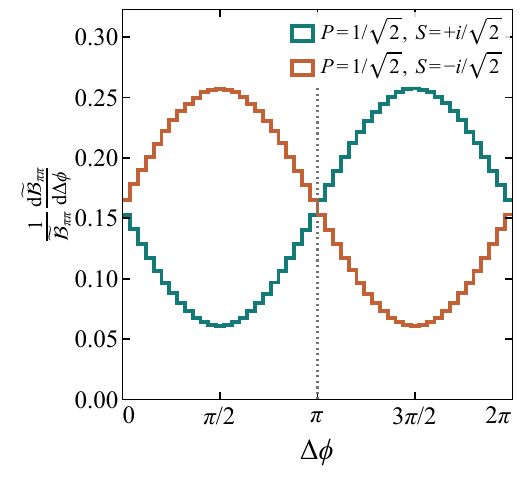}
 \caption{Normalized differential untagged time-integrated rate integrated over polar angles as defined in Eq.~\eqref{eq:polar-integrated-spectrum} plotted against the azimuthal angle difference, $\Delta \phi$, for two choices of $P$ and $S$ with $\phi_s^{\text{NP}}=0$. For these choices, the values of the total time-integrated rate, effective lifetime, and total $C\!P$ asymmetry take their SM values, while the phase contribution to $\mathcal{A}_{LR}^{\pi\pi}$ takes its maximal negative (teal) and positive (orange) values.}
 \label{fig:dipion-azimuth-spectrum}
\end{figure}

We define the relative left-right asymmetry of the final-state pions
\begin{equation}
  \mathcal A_{LR}^{\pi\pi} = \frac{1}{\Btpipiun}
 \left[
 \int_0^\pi d\Delta\phi\frac{d\Btpipiun}{ d\Delta\phi}
 -\int_\pi^{2\pi} d\Delta\phi\,\frac{d\Btpipiun}{d\Delta\phi}
 \right]\,,
 \label{eq:pipi-left-right}
\end{equation}
where
\begin{equation}
    \frac{ d\Btpipiun}{d\Delta\phi}
 =\int dc_- dc_+\,
 \frac{d^3\Btpipiun}{dc_- dc_+ d\Delta\phi}\,,
 \label{eq:polar-integrated-spectrum}
\end{equation}
eliminates the longitudinal spin dependence and the integration bounds in Eq.~\eqref{eq:pipi-left-right} are chosen to select only the coefficient of $C_\perp^s(c_\pm,\Delta\phi)$.
We find
\begin{equation}
   \mathcal{A}_{LR}^{\pi\pi} = -\frac{\pi}{4}
 \frac{|P||S|\bigl(\sin\delta_{SP}+y_s\sin\theta_{SP}\bigr)}
      {(|P|^2+|S|^2)(1+y_s\mathcal A_{\Delta\Gamma}^{\tau\tau})}\,.
 \label{eq:untag-LR-asymmetry}
\end{equation}
For illustrative purposes, we show in Figure~\ref{fig:dipion-azimuth-spectrum} the normalized, polar-integrated differential spectrum in Eq.~\eqref{eq:polar-integrated-spectrum} for $P=1/\sqrt{2}$ and $S=\pm i/\sqrt{2}$, fixing $\phi_s^{\text{NP}}=0$. These values of $P$ and $S$ are particularly interesting due to the fact that the standard observables, i.e the total time-integrated rate, effective lifetime, and total $C\!P$ asymmetry all take their SM values for these choices, whereas the magnitude of the phase-dependent contribution to the untagged relative left-right asymmetry in Eq.~\eqref{eq:untag-LR-asymmetry} is maximized.

This observable has the benefits of being an untagged, $C\!P$-odd quantity which is directly sensitive to the phases of $P$ and $S$, while remaining unsuppressed by mixing parameters. Conversely, in order to isolate the azimuthal directions to define $\mathcal{A}_{LR}^{\pi\pi}$, one must in principle reconstruct the full $\tau^\pm$ rest frames, which is challenging in the $(\pi\nu)(\pi\nu)$ channel. We note that this observable is similar to the acoplanarity angle analyses considered in Refs.~\cite{Chankowski:2004tb,Matsuzaki:2009fk,Desch:2003rw} for $B^0\to\tau^+\tau^-$ and $h\to\tau^+\tau^-$ decays in the $\tau^\pm\to\rho^\pm\nu$ mode.

For completeness, we also introduce the corresponding flavor-tagged observable 
\begin{equation}\begin{split}
 \mathcal{A}_{LR}^{\pi\pi,\text{(tag)}}
 &=\int_0^\pi\!d\Delta\phi\,
 \frac{dA_{C\!P}^{\pi\pi}}{d\Delta\phi}
 -\int_\pi^{2\pi}\!d\Delta\phi\,
 \frac{dA_{C\!P}^{\pi\pi}}{d\Delta\phi}
 =-\frac{\pi}{4}
 \frac{x_s\kappa_s |P||S|\cos\theta_{SP}}
      {(|P|^2+|S|^2)(1+y_s\mathcal A_{\Delta\Gamma}^{\tau\tau})}\,,
 \label{eq:pipi-tagged-lr-asymmetry}
\end{split}\end{equation}
which is sensitive to a different, $C\!P$-even phase combination, but shares the same downsides of $\mathcal{A}_{LR}^{\pi\pi}$ while also requiring flavor-tagging and featuring a $x_s\kappa_s$ suppression.

\subsection{Partially-inclusive observables}\label{sec:part-inclusive-observables}

In the previous sections, we have shown that the $B_s\to\tau^+\tau^-$ decay can be extensively probed by taking advantage of the perfect spin analyzing property of the $\tau^\pm\to\pi^\pm \nu$ decay mode. However, all of the observables introduced in Section~\ref{sec:exclusive-observables} are statistically suppressed by $\mathcal{B}_\pi^2\sim 1\%$. Here, we instead consider the partially-inclusive decay, $\bar B_s\to (\tau^\pm\to X^\pm)(\tau^\mp\to\pi^\mp\nu)$ where $X^\pm$ is any final state. The trade-off to gaining statistics is that all information of the $\tau^\pm$ spin correlation is lost when summing over one of the $\tau^\pm$ final states, but the single-spin information contained in $B_\parallel(\bm{s}_\pm)$ is still accessible. For a fixed observed pion charge, we obtain the time-integrated partially inclusive rate distribution from Eq.~\eqref{eq:pipi-zeta-Br} as
\begin{equation}
 \frac{d\widetilde{\mathcal B}^{(\zeta)}_{X^\pm\pi^\mp}}{dc_\mp}
 =\frac{1}{\mathcal B_\pi}
 \int_{-1}^{1}dc_\pm\int_0^{2\pi}d\Delta\phi\,
 \frac{d^3\Btpipi^{(\zeta)}}{dc_-\,dc_+\,d\Delta\phi}\,,
\end{equation}
where factor $1/\mathcal B_\pi$ accounts for summing over all decays of the inclusive $\tau$. Applying the same angular integration to the differential $C\!P$ asymmetry in Eq.~\eqref{eq:pipi-angular-observables} gives
\begin{equation}
 \frac{d A_{C\!P}^{X^\pm\pi^\mp}}{dc_\mp} =\frac{A_{C\!P}}{2} \pm\frac{\kappa_s\mathcal C_{\tau\tau}} {2(1+y_s\mathcal A_{\Delta\Gamma}^{\tau\tau})}\,c_\mp\,.
\end{equation}
To extract the second term, we then use the moment-asymmetry definition in Eq.~\eqref{eq:pipi-general-moment-asymm} with the partially-inclusive differential $C\!P$ asymmetry along with the pion energy, which is sensitive to $c_\pm$, as shown in Eq.~\eqref{eq:pion-energy}. As in the dipion mass moment asymmetry of Eq.~\eqref{eq:pipi-mass-moment-asymmetry}, any angle-independent terms in the quantity $w$ give contributions proportional to $A_{C\!P}$. For the pion energy in Eq.~\eqref{eq:pion-energy}, this contribution is $\gamma_\tau E_\pi^*A_{C\!P}$. Like $\langle m_{\pi\pi}^2\rangle_\parallel$, the factor $\gamma_\tau E_\pi^*$ depends only on the masses in Table~\ref{tab:sm-inputs} and can be subtracted from the pion energy in the $B_s$ rest frame to obtain the shifted moment asymmetry
\begin{equation}
\label{eq:xpi-energy-moment-asymmetry}
 [\hat E_{\pi^\mp}]_{X^\pm\pi^\mp} \equiv [E_{\pi^\mp}-\gamma_\tau E_\pi^*]_{X^\pm\pi^\mp} =\pm\frac{\gamma_\tau\beta_\tau p_\pi^*\kappa_s\mathcal C_{\tau\tau}}{3(1+y_s\mathcal A_{\Delta\Gamma}^{\tau\tau})}\,,
\end{equation}
which, similar to the pion energy difference moment asymmetry in Eq.~\eqref{eq:energy-moment-asymmetry}, directly probes $\mathcal{C}_{\tau\tau}$ in a term suppressed by $\kappa_s$.

\subsection{Summary of observables}

\begin{table}[t]
    \centering
    \caption{Summary of observables presented in Sections~\ref{sec:spinDepententBstautau} and~\ref{sec:pipi} for the $B_s\to\tau^+\tau^-$ decay. Along with each observable, we show its dependence on $P$ and $S$ up to overall factors and additive terms independent of $P$ and $S$, along with parametric suppressions beyond the $B_s\to\tau^+\tau^-$ branching ratio, as well as a list of factors in the final column illustrating the experimental requirements of each observable. These are given by the efficiency to tag the specific $B_s\to(\tau\to X)(\tau\to X')$ mode(s) ($\epsilon_{XX'}$, $\epsilon_{X(\pi\nu)}$, and $\epsilon_{(\pi\nu)(\pi\nu)}$), production flavor tagging ($\epsilon_{\text{tag}}$), secondary vertex reconstruction ($\epsilon_{\text{vert}}$), individual pion four-momentum reconstruction ($\epsilon_{p_\pi}$), $B_s$ rest-frame reconstruction ($\epsilon_{B_s}$) and $\tau^\pm$ rest frame reconstruction ($\epsilon_\tau$). The experimental reconstruction factors describe requirements for measuring the given observable and should not be read as a product of independent efficiencies.}
    \label{tab:observables}
    \setlength{\tabcolsep}{5pt}
    \begin{tabular}{llll}
        \toprule
        Observable & $P,S$ dependence & Param. & Exp. \\
        \midrule

        $\Btun$
        & $a_P|P|^2 + a_S|S|^2$
        & ---
        & $\epsilon_{XX'}$ \\[1.15em]

        ${A}_{C\!P}$
        & $\dfrac{|P|^2\sin\theta_P - |S|^2\sin\theta_S}{a_P|P|^2 + a_S|S|^2}$
        & $x_s\kappa_s$
        & $\epsilon_{XX'}$, $\epsilon_{\text{tag}}$ \\[1.15em]

        $\tau_{\tau\tau}$
        & $\dfrac{|P|^2\cos\theta_P - |S|^2\cos\theta_S}{a_P|P|^2 + a_S|S|^2}$
        & $y_s$
        & $\epsilon_{XX'}$, $\epsilon_{B_s}$, $\epsilon_{\text{vert}}$ \\[1.15em]

        $\left\langle m_{\pi\pi}^2\right\rangle_{\pi\pi}$
        & $\dfrac{a_P|P|^2 - a_S|S|^2}{a_P|P|^2 + a_S|S|^2}$
        & $\mathcal{B}_\pi^2$
        & $\epsilon_{(\pi\nu)(\pi\nu)}$, $\epsilon_{p_\pi}^2$ \\[1.15em]

        $\left\langle\hat m_{\pi\pi}^{\prime2}\right\rangle_{\pi\pi}$
        & $\dfrac{a_P|P|^2 - a_S|S|^2}{a_P|P|^2 + a_S|S|^2}$
        & $\mathcal{B}_\pi^2$
        & $\epsilon_{(\pi\nu)(\pi\nu)}$, $\epsilon_{p_\pi}^2$, $\epsilon_{B_s}$ \\[1.15em]

        $\left[\hat{m}_{\pi\pi}^2\right]_{\pi\pi}$
        & $\dfrac{|P|^2\sin\theta_P + |S|^2\sin\theta_S}{a_P|P|^2 + a_S|S|^2}$
        & $\mathcal{B}_\pi^2$, $x_s\kappa_s$
        & $\epsilon_{\text{tag}}$, $\epsilon_{(\pi\nu)(\pi\nu)}$,
        $\epsilon_{p_\pi}^2$ \\[1.15em]

        $[\hat m_{\pi\pi}^{\prime2}]_{\pi\pi}$
        & $\dfrac{|P|^2\sin\theta_P + |S|^2\sin\theta_S}{a_P|P|^2 + a_S|S|^2}$
        & $\mathcal{B}_\pi^2$, $x_s\kappa_s$
        & $\epsilon_{\text{tag}}$, $\epsilon_{(\pi\nu)(\pi\nu)}$,
        $\epsilon_{p_\pi}^2$, $\epsilon_{B_s}$ \\[1.15em]

        $\mathcal{A}_{LR}^{\pi\pi}$
        & $\dfrac{|P||S|(\sin\delta_{SP} + y_s\sin\theta_{SP})}{a_P|P|^2 + a_S|S|^2}$
        & $\mathcal{B}_\pi^2$
        & $\epsilon_{(\pi\nu)(\pi\nu)}$, $\epsilon_{p_\pi}^2$,
        $\epsilon_\tau$ \\[1.15em]

        $\mathcal{A}_{LR}^{\pi\pi,\text{(tag)}}$
        & $\dfrac{|P||S|\cos\theta_{SP}}{a_P|P|^2 + a_S|S|^2}$
        & $\mathcal{B}_\pi^2$, $x_s\kappa_s$
        & $\epsilon_{\text{tag}}$, $\epsilon_{(\pi\nu)(\pi\nu)}$,
        $\epsilon_{p_\pi}^2$, $\epsilon_\tau$ \\[1.15em]

        $\left[\Delta E_\pi\right]_{\pi\pi}$
        & $\dfrac{|P||S|\cos\delta_{SP}}{a_P|P|^2 + a_S|S|^2}$
        & $\mathcal{B}_\pi^2$, $\kappa_s$
        & $\epsilon_{\text{tag}}$, $\epsilon_{(\pi\nu)(\pi\nu)}$,
        $\epsilon_{p_\pi}^2$, $\epsilon_{B_s}$ \\[1.15em]

        $[\hat{E}_{\pi^\mp}]_{X^\pm\pi^\mp}$
        & $\dfrac{|P||S|\cos\delta_{SP}}{a_P|P|^2 + a_S|S|^2}$
        & $\mathcal{B}_\pi$, $\kappa_s$
        & $\epsilon_{\text{tag}}$, $\epsilon_{X(\pi\nu)}$,
        $\epsilon_{p_\pi}$, $\epsilon_{B_s}$ \\[0.5em]

        \bottomrule
    \end{tabular}
\end{table}

Here, we provide a brief summary of the observables given in Sections~\ref{sec:spinDepententBstautau} and~\ref{sec:pipi}. In Table~\ref{tab:observables}, we give each observable, its primary $P$- and $S$-dependence, its parametric suppressions, and potential experimental considerations which factor into the measurements of each observable. Note that for the latter, this should not be taken as an exhaustive list of sources of experimental uncertainty, but instead as the minimal set of requirements necessary to measure each observable, listed for illustrative and comparative purposes.

Table~\ref{tab:observables} shows that it is challenging to say a priori which observables can more effectively probe the $B_s\to\tau^+\tau^-$ decay, particularly for the untagged observables which do not receive parametric mixing suppression. For example, the $\mathcal{A}_{\Delta\Gamma}^{\tau\tau}$-dependence in the effective lifetime receives a $y_s\sim 6\%$ parametric suppression versus the $\mathcal{B}_{\pi}^2\sim 1\%$ of the $(\pi\nu)(\pi\nu)$ observables, but also requires secondary vertex reconstruction which is likely challenging to achieve to high precision for the $B_s\to\tau^+\tau^-$ mode. In practice, this distinction can only be made with realistic experimental considerations, motivating dedicated future studies in the context of FCC-ee.

\section{Complementary sensitivities of observables}
\label{sec:complementarity}
In this section, we compare how the observables introduced above could constrain $P$ and $S$, through which heavy new physics can affect $B_s\to\tau^+\tau^-$. In Section~\ref{sec:stat-uncert}, we derive the statistical uncertainties as functions of the number of pure signal events $N$, and in Section~\ref{sec:results}, we use the same $N$ for each observable to illustrate their relative sensitivity and complementarity. This choice isolates the information contained in each observable from the experimental requirements of measuring them. For example, the dipion invariant mass requires only the two pion momenta, while a tagged asymmetry additionally requires flavor tagging. In a realistic analysis, the usable signal yields would therefore differ, backgrounds would add statistical fluctuations, and effects such as non-uniform acceptance or mistagging could shift moments or dilute asymmetries. Our comparison assumes a pure signal sample with ideal reconstruction and flavor tagging, and includes only statistical uncertainties. We emphasize that the results of this section are strictly meant for relative comparison between observables when considered on equal footing, not sensitivity projections for future experiments.

\subsection{Statistical uncertainties}\label{sec:stat-uncert}
To illustrate the sensitivity and complementarity of the observables introduced in the previous sections, we first estimate their expected statistical uncertainties under the SM hypothesis for a given number of signal events. To do so, we consider different classes of observables based on their statistical treatment.

\subsubsection*{Untagged, time-integrated rate}

The expected number of signal events in a particular channel is
\begin{equation}\label{eq:neffective}
    \overline{N} = N_{B_s} \frac{\widetilde{\mathcal{B}}^{(\mathrm{untag})}}{2} b \epsilon_s\,,
\end{equation}
where $N_{B_s}$ is the total number of produced $B_s$ and $\bar{B}_s$ mesons, $b\in\{1, \mathcal{B}_\pi, \mathcal{B}_\pi^2\}$ for the fully inclusive, partially inclusive, and dipion channels, respectively, and $\epsilon_s$ is the corresponding signal efficiency. Under the SM hypothesis we define 
\begin{equation}\label{eq:neffective-sm}
    N \equiv \overline{N}_\mathrm{SM} = N_{B_s} \frac{\widetilde{\mathcal{B}}^{(\mathrm{untag})}_\mathrm{SM}}{2} b \epsilon_s\,.
\end{equation}
The statistical uncertainty on the untagged, time-integrated rate then follows from the Poisson statistics of the signal yield
\begin{equation}    \frac{\sigma\left({\widetilde{\mathcal{B}}^{(\mathrm{untag})}_\mathrm{SM}}\right)}{\widetilde{\mathcal{B}}^{(\mathrm{untag})}_\mathrm{SM}} = \frac{1}{\sqrt{N}}\,.
\end{equation}

\subsubsection*{Effective lifetime} The statistical estimator of a generic moment of a distribution from $N$ events is
\begin{equation}
\widehat{\langle w\rangle}=\frac{1}{N}\sum_{i=1}^{N}w_i \,,
\end{equation}
where $w_i$ is the value of the quantity $w$ measured in the $i$th event. The variance of the estimator is given by
\begin{equation}
    \sigma^2 \left(\widehat{\langle w\rangle}\right) = \frac{1}{N} \left(\langle w^2\rangle - \langle w\rangle^2\right)\,.
\end{equation}
For first moments this corresponds to additionally computing the second moments of the distributions. We first apply this expression to the effective lifetime $\tau_{\tau\tau} = \langle t \rangle_t$, which corresponds to the first moment of the untagged decay-time distribution when integrated over time. In the SM, where $\mathcal{A}_{\Delta\Gamma}^{\tau\tau}=1$, the normalized decay-time distribution reduces to
\begin{equation}
    \frac{1}{\Btun_{\rm SM}}\left.\sum_{\zeta=\pm1}\Gamma^{(\zeta)}(t)\right|_{\rm SM} = \Gamma_H e^{-\Gamma_H t}\,.
\end{equation}
The moments of the proper decay time in the SM are thus given by
\begin{equation}
    \langle t^n\rangle_{t,\rm SM} = \Gamma_H \int_0^\infty \mathrm{d}t\, t^n e^{-\Gamma_H t} = \frac{n!}{\Gamma_H^n}\,.
\end{equation}
Using the first and second moments, we obtain the statistical uncertainty on the effective lifetime in the SM,
\begin{equation}
    \sigma(\tau_{\tau\tau}^\mathrm{SM}) = \frac{1}{\Gamma_H\sqrt{N}}\,= \frac{\tau_{\tau\tau}^{\rm SM}}{\sqrt{N}} \,.
\end{equation}

\subsubsection*{Counting asymmetries} For the counting asymmetries the estimator is
\begin{equation}
\widehat A=\frac{N_1-N_2}{N_1+N_2}\,,
\end{equation}
with an appropriate definition of the two categories of events $N_1$ and $N_2$: for $A_{C\!P}$ (Eq.~\eqref{eq:tautau-integrated-cp}), $N_1$ and $N_2$ count events tagged as an initially produced $\bar B_s$ and $B_s$, respectively, for $\mathcal A_{LR}^{\pi\pi}$ (Eq.~\eqref{eq:pipi-left-right}), they count events with $\Delta\phi\in[0,\pi)$ and $\Delta\phi\in[\pi,2\pi)$, respectively, summing over both production flavors, and for $\mathcal{A}_{LR}^{\pi\pi,\text{(tag)}}$ (Eq.~\eqref{eq:pipi-tagged-lr-asymmetry}), $N_1$ counts $\bar B_s$ events in the first interval and $B_s$ events in the second, while $N_2$ counts the two remaining combinations. 

For a fixed total number of events $N=N_1+N_2$, the associated statistical variance is
\begin{equation}
\sigma^2(\widehat A)=\frac{1-A^2}{N} \,,
\end{equation}
and, as all considered asymmetries vanish in the SM, their uncertainty is simply
\begin{equation}
    \sigma(A_\mathrm{SM}) = \frac{1}{\sqrt{N}}\,.
\end{equation}

\subsubsection*{Untagged kinematic moments} We next consider the untagged kinematic moments introduced in Sec.~\ref{sec:exclusive-observables}. In order to determine the statistical uncertainty on $\langle m_{\pi\pi}^2\rangle_{\pi\pi}$, we must compute the second moment of the squared dipion invariant mass. In the SM, the normalized untagged angular distribution reduces to
\begin{equation}
    \left.
    \frac{1}{\Btpipiun}
    \frac{d^3\Btpipiun}{dc_-dc_+d\Delta\phi}
    \right|_{\rm SM}
    = \frac{1}{8\pi}
    \left[C_0(c_\pm,\Delta\phi)+C_\perp^c(c_\pm,\Delta\phi)\right]\,.
\end{equation}
Then using Eq.~\eqref{eq:pipi-mass-angular-form}, we obtain
\begin{equation}
\begin{split}
\langle m_{\pi\pi}^4\rangle_{\pi\pi,\rm SM}
-\langle m_{\pi\pi}^2\rangle_{\pi\pi,\rm SM}^2&=
\frac{64}{9}\gamma_\tau^4\beta_\tau^2
(E_\pi^*)^2(p_\pi^*)^2 \\
&+\frac{8}{81}(p_\pi^*)^4
\Big[4\gamma_\tau^4(1+\beta_\tau^2)^2
-2\gamma_\tau^2(1+\beta_\tau^2)+7\Big]\,,
\label{eq:dipion-mass-second-moment}
\end{split}
\end{equation}
which enters directly into the variance. Note that the first term is purely longitudinal, whereas the second term combines both longitudinal and transverse contributions. Together they give
\begin{equation}
    \sigma(\langle m_{\pi\pi}^2\rangle_{\pi\pi, {\rm SM}})
    = \frac{4.0\,\mathrm{GeV}^2}{\sqrt{N}}\,.
\end{equation}
We find that the first term in Eq.~\eqref{eq:dipion-mass-second-moment} is approximately four times larger than the second term, despite arising from terms in $m_{\pi\pi}^2$ which do not contribute to the first moment.
\begin{figure}[t]
 \centering
 \includegraphics[width=0.47\linewidth]{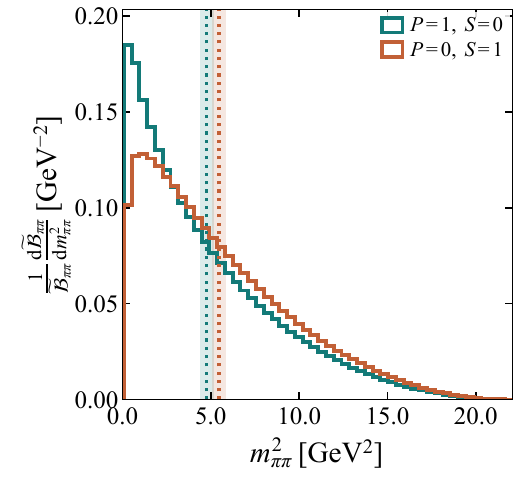}\hfill
 \includegraphics[width=0.47\linewidth]{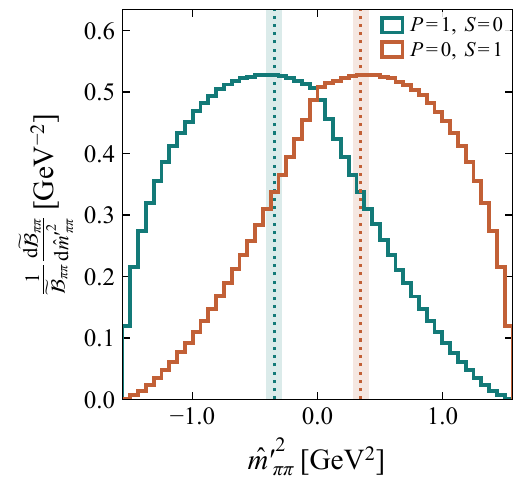}
 \caption{Comparison of the normalized untagged spectrum with respect to the unoptimized (left) and optimized (right) dipion invariant masses for two different choices of $P$ and $S$. Vertical dotted lines and surrounding shaded regions are the mean (optimized) invariant mass values and statistical uncertainties for $N=100$. See text for further details.}
 \label{fig:dipion-mass-spectra}
\end{figure}
As discussed, the subtractions in Eq.~\eqref{eq:pipi-optimized-mass} to form the optimized dipion mass do not affect the first moment of the shifted dipion mass\footnote{We essentially have an observable $X$ composed of two contributions $X=Y+Z$. Assuming $Y$ depends on NP while $Z$ does not, we can define $X^\prime = X - (Z - \langle Z \rangle)$, which then clearly satisfies $\langle X^\prime\rangle = \langle X\rangle$. However, at the event level $X^\prime= Y + \langle Z \rangle$, so $Z$ no longer introduces statistical fluctuations.}
but its variance in the SM is reduced to
\begin{equation}
\langle(\hat{m}_{\pi\pi}^{\prime2})^2\rangle_{\pi\pi,\rm SM}
-\langle\hat{m}_{\pi\pi}^{\prime2}\rangle_{\pi\pi,\rm SM}^2=\frac{56}{81}(p_\pi^*)^4 \,,
\end{equation}
so that
\begin{equation}
\sigma(\langle\hat{m}_{\pi\pi}^{\prime2}\rangle_{\pi\pi, {\rm SM}})=\frac{0.65\,\mathrm{GeV}^2}{\sqrt N}.
\end{equation}
As an illustration, we show in Figure~\ref{fig:dipion-mass-spectra} the spectra with respect to the unoptimized and optimized dipion invariant mass for the cases of $P=1$, $S=0$ and $P=0$, $S=1$. For the unoptimized spectrum, we observe long, nearly degenerate tails of both distributions, which dominate the determination of the mean value and statistical uncertainty, while the optimized distributions are more tightly peaked, resulting in much more distinct means and smaller uncertainties.

We reiterate that, while the dipion invariant mass moment is Lorentz invariant and can be measured in the lab frame, the optimized dipion mass moment requires additional experimental reconstruction of the $B_s$ rest frame. Its improved statistical precision therefore may come at the expense of a reduction of usable signal events and introduction of additional systematic uncertainties. A dedicated experimental sensitivity study would be needed to fully determine their relative sensitivities.

\subsubsection*{Kinematic moment asymmetries}

Finally, we consider the flavor-tagged moment asymmetries, whose estimator is
\begin{equation}
    \widehat{[w]} = \frac{1}{N}\sum_{i=1}^N \zeta_i w_i\,,
\end{equation}
where $\zeta_i$ denotes the initial flavor of the $B_s$ meson in the $i$th event. Since $\zeta_i^2=1$, the variance of the estimator is given by
\begin{equation}
    \sigma(\widehat{[w]})^2
    = \frac{1}{N}\left(
    \langle w^{2}\rangle
    - [w]^2\right)\,.
\end{equation}
All the considered moment asymmetries vanish in the SM, such that
\begin{equation}
    \sigma([w]_{\rm SM})
    = \sqrt{\frac{\langle w^{2}\rangle_{\rm SM}}
    {N}}\,.
\end{equation}

We consider the shifted dipion mass moment asymmetry $[\hat{m}_{\pi\pi}^2]_{\pi\pi}$ (Eq.~\eqref{eq:shifted-dipion-mass-asymmetry}), the pion energy difference moment asymmetry $[\Delta E_\pi]_{\pi\pi}$ (Eq.~\eqref{eq:energy-moment-asymmetry}), and the shifted partially inclusive pion energy moment asymmetry $[\hat{E}_{\pi^\mp}]_{X^\pm\pi^\mp}$ (Eq.~\eqref{eq:xpi-energy-moment-asymmetry}). We obtain the associated SM second moments as
\begin{equation}
\begin{aligned}
    \langle (\hat{m}_{\pi\pi}^2)^2\rangle_{\pi\pi,\rm SM}
    ={}& \langle m_{\pi\pi}^4\rangle_{\pi\pi,\rm SM}
    - \langle m_{\pi\pi}^2\rangle_{\pi\pi,\rm SM}^2
    + \frac{16}{81}(p_\pi^*)^4\,,\\
    \langle (\Delta E_\pi)^2\rangle_{\pi\pi,\rm SM}
    ={}& \frac{8}{9}\gamma_\tau^2\beta_\tau^2(p_\pi^*)^2\,,\\
    \langle (\hat{E}_{\pi^\mp})^2\rangle_{X^\pm\pi^\mp,\rm SM}
    ={}& \frac{1}{3}\gamma_\tau^2\beta_\tau^2(p_\pi^*)^2\,,
\end{aligned}
\end{equation}
so that their SM statistical uncertainties are
\begin{equation}
\begin{aligned}
    \sigma([\hat{m}_{\pi\pi}^2]_{\pi\pi, \rm SM})
    &= \frac{4.0\,\mathrm{GeV}^2}{\sqrt{N}}\,,\\
    \sigma([\Delta E_\pi]_{\pi\pi, \rm SM})
    &= \frac{0.94\,\mathrm{GeV}}{\sqrt{N}}\,,\\
    \sigma([\hat{E}_{\pi^\mp}]_{X^\pm\pi^\mp, \rm SM})
    &= \frac{0.58\,\mathrm{GeV}}{\sqrt{N}}\,.
\end{aligned}
\end{equation}
We can apply the same event-by-event subtraction of the longitudinal terms used for the untagged mass moment in Eq.~\eqref{eq:pipi-optimized-mass} to the dipion mass moment asymmetry. Using Eqs.~\eqref{eq:shifted-dipion-mass-asymmetry} and~\eqref{eq:exclusive-angular-moments}, we find
\begin{equation}
    [\hat{m}_{\pi\pi}^{\prime2}]_{\pi\pi}
    = -2(p_\pi^*)^2[C_\perp^c(c_\pm,\Delta\phi)]_{\pi\pi}
    = [\hat{m}_{\pi\pi}^2]_{\pi\pi}\,.
\end{equation}
The second moment of the optimized weight in the SM is
\begin{equation}
    \langle (\hat{m}_{\pi\pi}^{\prime2})^2\rangle_{\pi\pi,\rm SM}
    = \frac{8}{9}(p_\pi^*)^4\,,
\end{equation}
which gives a considerably reduced statistical uncertainty
\begin{equation}
    \sigma([\hat{m}_{\pi\pi}^{\prime2}]_{\pi\pi, \rm SM})
    = \frac{0.74\,\mathrm{GeV}^2}{\sqrt{N}}\,.
\end{equation}

\subsubsection*{Predictions and uncertainties in the SM}

\begin{table}[t]
    \centering
    \caption{SM predictions with theory uncertainties given inputs in Table~\ref{tab:sm-inputs}, and expected statistical uncertainties $\sigma$ for $N$ usable signal events. We note that $\Btun$ is a flavor-summed quantity, and the per-meson integrated rate is $\Btun/2$. A discussion on the theory uncertainties of the dipion invariant mass moments can be found in the surrounding text.}
    \label{tab:sm-predictions}
    \begin{tabular}{llr}
        \toprule
        Observable & SM prediction & $\sqrt{N}\,\sigma$ \\
        \midrule
        $\Btun$ & $1.56(4)\times 10^{-6}$ & $1.56\times 10^{-6}$ \\[0.25em]
        $A_{C\!P}$ & $0$ & $1$ \\[0.25em]
        $\tau_{\tau\tau}$ & $1.610(8)$ ps & $1.610$ ps \\[0.25em]
        $\left\langle m_{\pi\pi}^2\right\rangle_{\pi\pi}$ & $4.77$ GeV$^2$ & $4.0$ GeV$^2$  \\[0.25em]
        $\left\langle\hat m_{\pi\pi}^{\prime2}\right\rangle_{\pi\pi}$ & $-0.347$ GeV$^2$ & $0.65$ GeV$^2$ \\[0.25em]
        $[\hat m_{\pi\pi}^2]_{\pi\pi}$ & $0$ & $4.0$ GeV$^2$  \\[0.25em]
        $[\hat m_{\pi\pi}^{\prime2}]_{\pi\pi}$ & $0$ & $0.74$ GeV$^2$ \\[0.25em]
        $\mathcal A_{LR}^{\pi\pi}$ & $0$ & $1$ \\[0.25em]
        $\mathcal{A}_{LR}^{\pi\pi,\text{(tag)}}$ & $0$ & $1$ \\[0.25em]
        $[\Delta E_\pi]_{\pi\pi}$ & $0$ &  $0.94$ GeV\\[0.25em]
        $[\hat E_{\pi^\mp}]_{X^\pm\pi^\mp}$ & $0$ & $0.58$ GeV\\
        \bottomrule
    \end{tabular}
\end{table}
For convenience, we have collected the SM predictions along with theory uncertainties for each observable and their associated statistical uncertainties for $N$ selected events in Table~\ref{tab:sm-predictions}. Many of the $\tau^\pm\to\pi^\pm \nu$ mode observables introduced in Section~\ref{sec:pipi} are null tests of the SM and therefore have no associated uncertainty. On the other hand, the dipion invariant mass moments are non-zero and at leading order only depend on the involved particle masses, leading to extremely small (sub-per-mille) uncertainties, which are likely unrealistic in light of radiative corrections. The authors of Ref.~\cite{Huang:2023nli} found $\sim0.04\%$ leading-logarithmic QED corrections to the branching ratio, but additional corrections can affect the angular distribution and moments. For example, long-distance threshold effects are particularly relevant for processes involving heavy final-state charged particles and have been shown to contribute percent-level corrections in semi-leptonic exclusive rates~\cite{deBoer:2018ipi,Cali:2019nwp} and inclusive moments~\cite{Bigi:2023cbv}. Bremsstrahlung effects in the $\tau^\pm\to\pi^\pm\nu$ decay can also alter the spin-analyzing property of this mode, potentially enhanced by large, cut-dependent logarithms in photon non-inclusive measurements. We therefore expect that radiative corrections can give $O(\%)$ corrections to the values given in Table~\ref{tab:sm-predictions}, though exact uncertainties are difficult to quantify and their inclusion is beyond the scope of this work. However, since many of these effects are directly calculable (see e.g. Refs.~\cite{Beneke:2017vpq,Beneke:2019slt} for examples in the muonic decay) along with the recent implementation of the $\tau\to P\nu(\gamma)$ decay into the PHOTOS Monte Carlo generator~\cite{Baghel:2026urj}, the associated theory uncertainties after inclusion of radiative effects are likely to be negligible compared to the experimental uncertainties associated to the measurement of these observables.

\subsection{Results for fixed $N$ events}\label{sec:results}
Here, we illustrate the sensitivities of the observables in Table~\ref{tab:sm-predictions} using the same number $N$ of usable signal events for each, neglecting any background, detector, or reconstruction considerations. We note that in practice the inclusive observables could have access to higher statistics than the $(\pi\nu)(\pi\nu)$-specific observables. However, the untagged time-integrated rate eventually becomes dominated by theory uncertainties, which are currently of order of a few percent, and with an appropriate choice of the effective number of events we can effectively capture this effect as well. The effective lifetime requires reconstruction of the $B_s$ proper decay time, which depends on the precision of the measured decay vertex and $B_s$ momentum. We expect difficulties associated with these in the $\tau$ modes, but as we do not attempt to perform a full experimental prospects analysis in this work, it is hard to quantify the associated uncertainties. Therefore, we interpret the chosen $N$ as illustrative. Finally, the inclusive $C\!P$ asymmetry has negligible theory uncertainties and could, assuming good tagging efficiencies, benefit from a larger number of events available from inclusive decay modes. Nevertheless, we opt to demonstrate the sensitivities of all observables using the same $N$, leaving more realistic comparisons to dedicated future experimental sensitivity analyses.

For reference, we consider the upper-limit of the number of $\bar B_s, B_s\to(\tau^+\to\pi^+\nu)(\tau^-\to\pi^-\nu)$ events at the Tera-$Z$ run of FCC-$ee$
\begin{equation}
    N^{\text{FCC}}_{\pi\pi} \lesssim N_Z\times\mathcal{B}(Z\to b\bar b)\times (2f_s) \times\frac{\tilde{\mathcal{B}}^{(\mathrm{untag})}_\mathrm{SM}}{2}\times\mathcal{B}_\pi^2\,,
\end{equation}
where $N_Z\approx 6\times10^{12}$ is the number of $Z$-bosons produced~\cite{FCC:2025lpp}, $\mathcal{B}(Z\to b\bar b)\approx 15\%$~\cite{ParticleDataGroup:2026mpi} is the $Z\to b\bar b$ branching ratio, and $f_s\approx 10\%$~\cite{HeavyFlavorAveragingGroupHFLAV:2024ctg} is the $B_s$ fragmentation fraction. With this, we find
\begin{equation}\label{eq:nFCC}
    N^{\text{FCC}}_{\pi\pi}\lesssim 1700\,,
\end{equation}
which gives the upper-bound on the number of events at FCC, where one of the two produced $b$-quarks hadronizes into a $\bar B_s$ (or equivalently into a $B_s$). With Eq.~\eqref{eq:nFCC} in mind, we consider two scenarios under the assumption that SM values of all observables are measured up to the associated statistical uncertainties: $N=1000$, which effectively corresponds to $\epsilon_s\approx 59\%$ in Eq.~\eqref{eq:neffective-sm} for $(\pi\nu)(\pi\nu)$ observables and $N=100$, which corresponds to $\epsilon_s\approx 6\%$. We discuss each scenario in more detail in the following.

\subsubsection*{$\bm{N=1000}$ scenario}
\begin{figure}[t]
 \centering
 \includegraphics[width=0.33\linewidth]{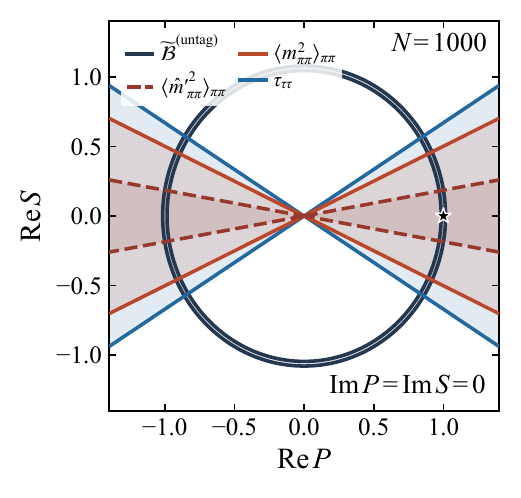}\hfill
 \includegraphics[width=0.33\linewidth]{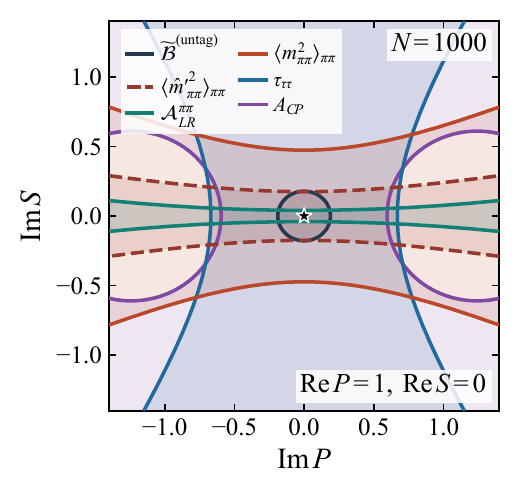}\hfill
 \includegraphics[width=0.33\linewidth]{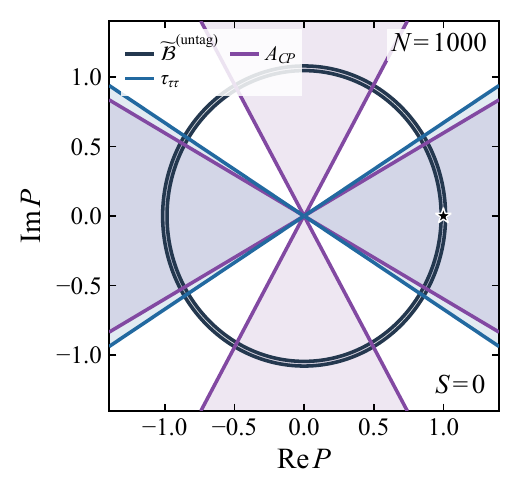}\par
 \includegraphics[width=0.33\linewidth]{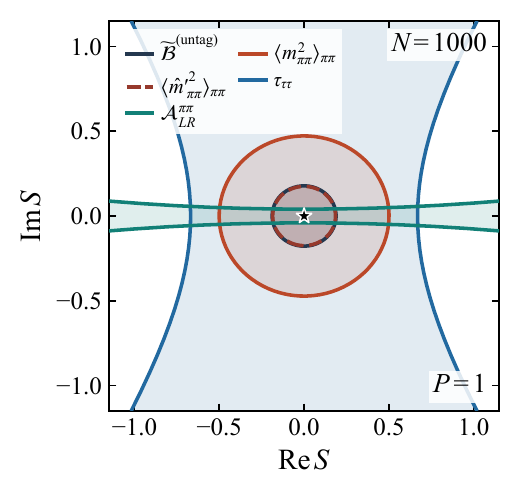}\hfill
 \includegraphics[width=0.33\linewidth]{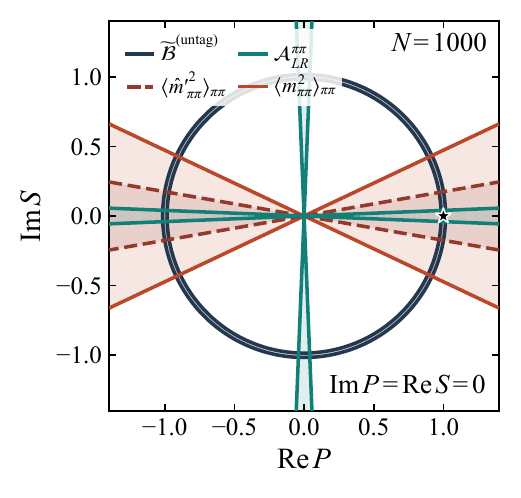}\hfill
 \includegraphics[width=0.33\linewidth]{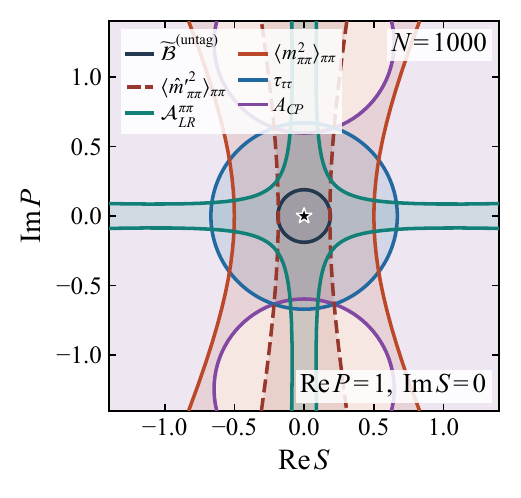}
 \caption{Sensitivities of various observables, shown as $1\sigma$ contours, for six different $P$ and $S$ scenarios assuming $N=1000$ effective samples. In each plot the SM point is denoted with a star. See text for details.}
 \label{fig:sensitivity-amplitude-planes}
\end{figure}

Although the statistical sensitivity of the time-integrated rate could in principle be improved with many more events from different $\tau$ decay channels, the current theoretical uncertainty in the SM prediction, given in Table~\ref{tab:sm-predictions}, is similar to $1/\sqrt{N}\approx 3.2\%$ for $N=1000$. For this reason, this scenario actually also approximately shows the maximal reach of $\Btun$, dominated by current theory uncertainties, which are however likely to improve by the time of data-taking at FCC-$ee$. As discussed before, we similarly take $N=1000$ also for the effective lifetime, despite potential experimental difficulties, and for the total $C\!P$ asymmetry, despite it potentially benefiting from a larger number of untagged events, for illustrative purposes.

We show the sensitivities of various observables considered in this work for six representative $P$ and $S$ scenarios in Figure~\ref{fig:sensitivity-amplitude-planes}, assuming $\phi_s^{\mathrm{NP}}=0$ throughout\footnote{The $C\!P$ phase introduced into $B_s-\bar B_s$ mixing from NP effects is constrained to be very small from $B_s\to J/\psi\phi$ decays~\cite{HeavyFlavorAveragingGroupHFLAV:2024ctg}.}. Starting with the $(\mathrm{Re}P, \mathrm{Re}S)$ plane in the upper left panel, with the imaginary parts of $P$ and $S$ set to zero, we see an elliptical sensitivity of the untagged time-integrated rate, as expected from Table~\ref{tab:observables}. It represents the most sensitive single constraint in this scenario, however, it can not resolve the associated degeneracy between $P$ and $S$. While the effective lifetime can help resolve some of this degeneracy, we observe that the dipion invariant mass moment carries a similar sensitivity in the same direction. The optimized dipion invariant mass moment clearly shows an even better sensitivity in this statistics-only treatment, although it does require a more careful experimental consideration than the dipion invariant mass.

In the upper middle panel we consider the $(\mathrm{Im}P,\mathrm{Im}S)$ plane with the real parts set to their SM values. The quadratic dependence of $\Btun$ gives an elliptical contour around the SM point. The inclusive $C\!P$ asymmetry and the untagged relative left-right asymmetry probe different directions, since their numerators are proportional to $\mathrm{Im}P$ and $\mathrm{Im}S$, respectively. The effective lifetime also constrains $\mathrm{Im}P$, while both dipion invariant mass moments primarily constrain $\mathrm{Im}S$. In this comparison, $\Btun$ gives the tightest constraint on $\mathrm{Im}P$, while the relative left-right asymmetry gives the tightest constraint on $\mathrm{Im}S$. However, the dipion invariant mass moments, arguably more experimentally accessible, may give important constraints in that same direction.

In the upper right panel, we vary $\mathrm{Re}P$ and $\mathrm{Im}P$ with $S=0$. The untagged time-integrated rate primarily constrains the magnitude, while the effective lifetime and the inclusive $C\!P$ asymmetry can help break some of its degeneracy. The untagged dipion mass moments take their SM values throughout this plane, and the scalar-pseudoscalar interference observables vanish. The tagged dipion mass moment asymmetries are in principle sensitive to this scenario, but remain below $1\sigma$ for $N=1000$.

In the lower left panel we study the $(\mathrm{Re}S, \mathrm{Im}S)$ plane with $P$ fixed to its SM value. In this scenario, $\Btun$ and both dipion mass moments depend on the same combination, giving concentric ellipses, with the optimized mass moment and $\Btun$ contours nearly coinciding. The effective lifetime is primarily sensitive to the real direction, while the numerator of the left-right asymmetry is proportional to $\mathrm{Im}S$, giving a narrow horizontal band and the strongest constraint in this direction.

Finally, on the last two panels we pair a real component of one amplitude with an imaginary component of the other. In the lower middle panel, $P$ is real and $S$ is purely imaginary, so $\mathcal{A}^{\tau\tau}_{\Delta \Gamma}$ and therefore the effective lifetime takes its SM value throughout the plot. The left-right asymmetry again helps break the time-integrated rate degeneracy to a four-fold one, while the dipion mass moments bring it to a two-fold degeneracy. In the last panel we consider real $S$ with imaginary $P$, fixing its real part to $1$. The left-right asymmetry vanishes along both axes and produces a cross-shaped region around the SM point, while the effective lifetime and $\Btun$ both give circular contours, the latter being more sensitive. The dipion invariant mass moments are primarily sensitive to the real direction, while the inclusive $C\!P$ asymmetry is primarily sensitive to the imaginary direction.

\begin{figure}[t]
 \centering
 \includegraphics[width=0.33\linewidth]{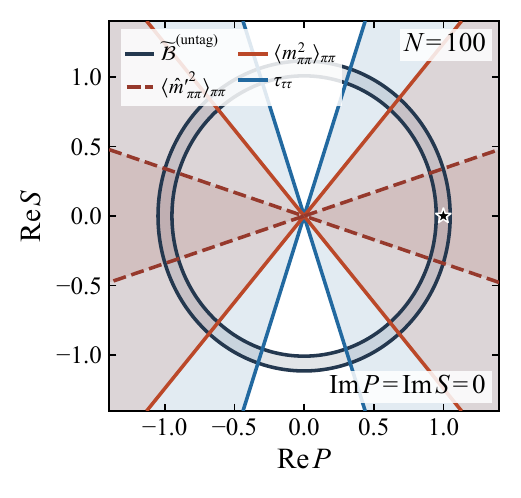}\hfill
 \includegraphics[width=0.33\linewidth]{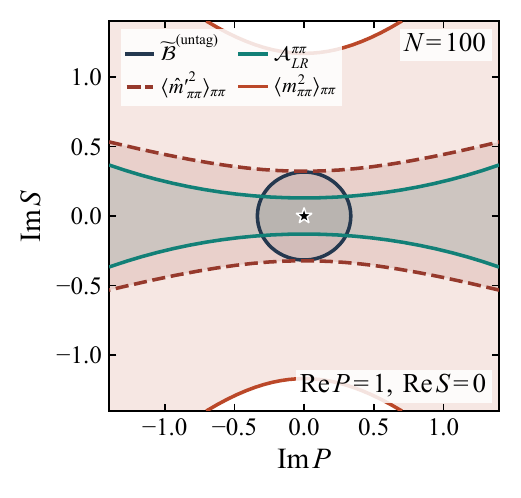}\hfill
 \includegraphics[width=0.33\linewidth]{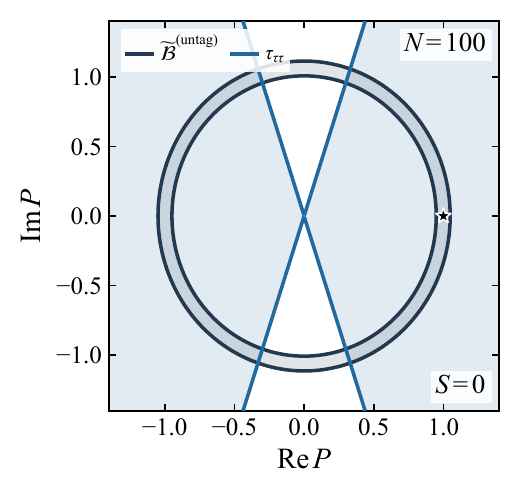}\par
 \includegraphics[width=0.33\linewidth]{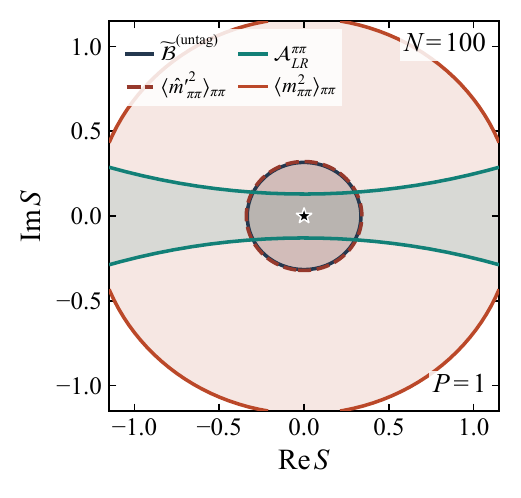}\hfill
 \includegraphics[width=0.33\linewidth]{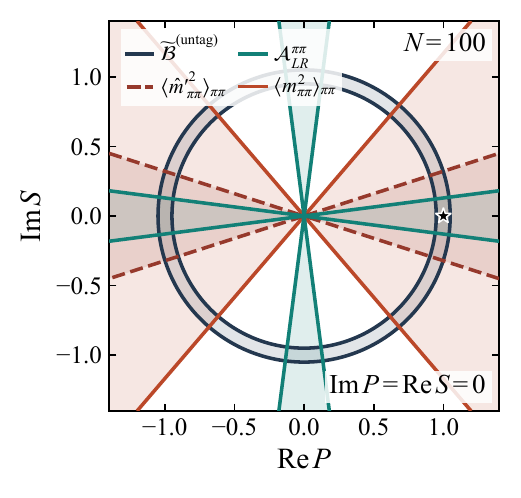}\hfill
 \includegraphics[width=0.33\linewidth]{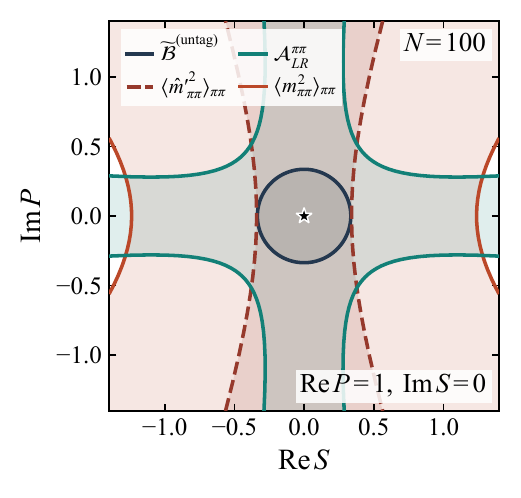}
 \caption{Sensitivities of various observables, shown as $1\sigma$ contours, for six different $P$ and $S$ scenarios assuming $N=100$ effective samples. In each plot the SM point is denoted with a star. See text for details.}
 \label{fig:sensitivity-amplitude-planes-100}
\end{figure}

We note that no tagged quantities introduced in Section~\ref{sec:pipi}, i.e. moment asymmetries and $\mathcal{A}_{LR}^{\pi\pi,\text{(tag)}}$, appear on the plots in Figure.~\ref{fig:sensitivity-amplitude-planes} due primarily to their suppression by mixing parameters. Since the $N=1000$ case considered here is already a generous assumption for any observables in the $(\pi\nu)(\pi\nu)$ mode, and although the $(X^\pm)(\pi^\mp\nu)$ mode gives a factor $\sim 10$ enhancement over the $(\pi\nu)(\pi\nu)$ mode, it is far from overcoming the $\kappa_s$-suppression in $[\hat E_{\pi^\mp}]_{X^\pm\pi^\mp}$, and we conclude that, although these observables are theoretically interesting for classifying the $B_s\to\tau^+\tau^-$ decay, they are likely not viable observables in the context of future experiments.

\subsubsection*{$\bm{N=100}$ scenario}

We consider the same $P$ and $S$ scenarios, as already discussed above, now with a smaller number of effective events, as shown in Figure~\ref{fig:sensitivity-amplitude-planes-100}. The statistical uncertainties are larger by a factor of $\sqrt{10}$ and the inclusive $C\!P$ asymmetry falls below $1\sigma$ sensitivity throughout the plotted ranges. However, as previously discussed, ${A}_{C\!P}$ is an inclusive quantity which exactly vanishes in the standard model, limited only by the flavor-tagging efficiency compared to $\Btun$, and we anticipate that it will benefit from a much higher effective $N$ than exclusive-mode observables.

The untagged time-integrated rate still constrains all six planes, while the effective lifetime only remains sensitive in the purely real scenario and in the complex $P$ plane. In the former, however, the dipion mass moments continue to provide competitive information, as they also do in most of the remaining scenarios. In the purely real scenario, the optimized moment at $N=100$ provides an even tighter constraint than the effective lifetime does with $N=1000$ in Figure~\ref{fig:sensitivity-amplitude-planes}. Finally, the left-right asymmetry also remains sensitive in a similar way as before, highlighting the potential strong complementarity of these observables when combined with the standard spin-summed ones.

\subsubsection*{Information beyond the time-integrated rate}
\begin{figure}[t]
 \centering
 \includegraphics[width=0.47\linewidth]{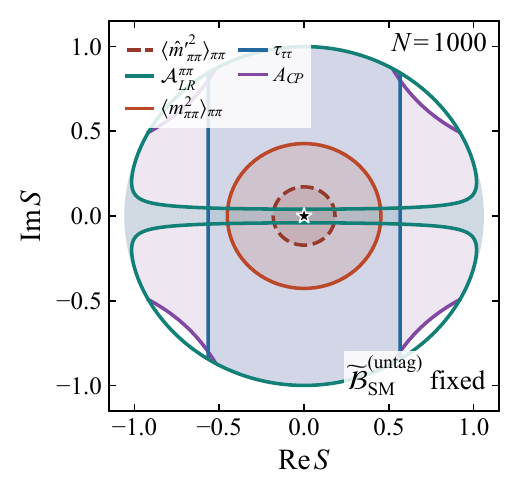}\hfill
 \includegraphics[width=0.47\linewidth]{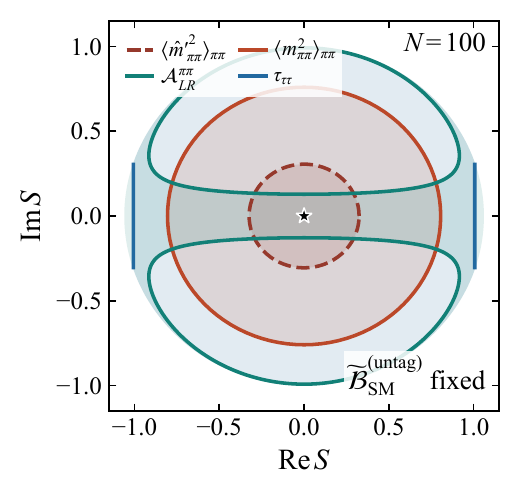}
 \caption{Individual $1\sigma$ contours in the $(\mathrm{Re}S, \mathrm{Im}S$) plane for $N=1000$ (left) and $N=100$ (right). At each point, the real, non-negative value of $P$ is fixed by requiring the untagged time-integrated rate equals its SM value. Outside of the elliptical region, no solution exists. The SM point is marked with a star.}
 \label{fig:sensitivity-fixed-branching}
\end{figure}
To additionally showcase the complementarity of various observables to the time-integrated rate, we show in Fig.~\ref{fig:sensitivity-fixed-branching} their sensitivities for both $N=1000$ and $N=100$ in the scenario in which we fix the untagged time-integrated rate to its SM value, but still allow NP in the scalar amplitude. To this end, we take $P$ to be real and non-negative, so that it is fixed via
\begin{equation}
P=\sqrt{1-\frac{1-y_s}{1+y_s}(\mathrm{Re}S)^2-(\mathrm{Im}S)^2}\,,
\end{equation}
which determines an ellipse in the $(\mathrm{Re}S, \mathrm{Im}S)$ plane, inside which the above equation has a real solution. In this internal region of the ellipse, every point gives the same (SM) time-integrated rate, $\Btun_{\text{SM}}$, while other observables still provide sensitivity. Both dipion invariant mass moments give important elliptical contours, while the left-right asymmetry provides the tightest constraint on $\mathrm{Im}S$. In particular, along $\mathrm{Re}S=0$ the time-integrated rate, effective lifetime, and inclusive $C\!P$ asymmetry all give SM values. The dipion mass moments and left-right asymmetry still constrain that direction, even for $N=100$.

\section{Conclusions}
\label{sec:conclusions}

In this work, we have explored how the spin information in $B_s\to\tau^+\tau^-$ can help distinguish scalar and pseudoscalar contributions to the decay, whose origin could be due to heavy New Physics. Using the perfect spin-analyzing power of $\tau^\pm\to\pi^\pm\nu$ we constructed several observables that could probe this information, with a primary focus on minimal event reconstruction.

In particular, we have shown that highly complementary information to the untagged time-integrated rate, effective lifetime, and $C\!P$ asymmetry can be accessed without full reconstruction of the $\tau^\pm$ frames through the moment of the dipion invariant mass, $m_{\pi\pi}^2$ and its optimized counterpart, $\hat m_{\pi\pi}^{\prime 2}$, the former requiring no frame reconstruction and the latter requiring the $B_s$ frame reconstruction while reducing the statistical uncertainty. Interestingly, we have shown that the moments of $m_{\pi\pi}^2$ and $\hat m_{\pi\pi}^{\prime 2}$ have the potential to outperform the effective lifetime when probing certain regions of parameter space, however dedicated studies are needed to gauge the validity of the assumptions leading to this comparison. Moreover, the untagged relative left-right asymmetry, $\mathcal A_{LR}^{\pi\pi}$, probes the scalar-pseudoscalar interference and is sensitive to their relative phase without requiring flavor tagging, but measuring it requires more kinematic reconstruction. In the benchmark of Fig.~\ref{fig:sensitivity-fixed-branching}, the dipion mass moments constrain the magnitude of a non-zero scalar amplitude, while the left-right asymmetry is sensitive to the imaginary direction. Both are sensitive even where the time-integrated rate, effective lifetime, and inclusive $C\!P$ asymmetry all take their SM values. We also found that the flavor-tagged dipion mass moment and left-right asymmetries probe additional phase combinations, while the pion-energy asymmetries probe the longitudinal $\tau$ polarization and provide access to $\mathcal C_{\tau\tau}$. The latter could also be measured in the partially inclusive channel, which increases the signal yield by accepting all decays of the non-analyzing $\tau$. However, $B_s$ oscillations suppress these tagged observables after time integration, and even the larger yield in the partially inclusive channel does not compensate for this suppression in the scenarios studied here. 

Taken together, the observables discussed in this work warrant a dedicated FCC-ee sensitivity analysis that would take into account the channel-dependent signal yields and backgrounds, detector acceptance and resolution, and reconstruction and selection efficiencies. The most relevant detector effects differ across the observables. The dipion invariant mass can be computed directly from the two charged-pion momenta, although selection could distort its distribution and shift the measured mean. The optimized moment additionally depends on the reconstructed $B_s$ momentum, so its resolution will determine how much of the statistical gain can be realized. For the left–right asymmetry, an incorrect assignment of the sign of $\sin\Delta\phi$ would dilute the signal, while unequal acceptance between the two azimuthal regions could bias the measurement. Finally, the flavor-tagged asymmetries would require separate studies of e.g.~mistag rates, although given our results, these might not be the most promising at near-future colliders.

Finally, while we have focused on the $\tau^\pm\to\pi^\pm\nu$ decays in this work, similar spin-analyzing arguments can be made for other $\tau^\pm$ decay modes. In particular, $\tau^\pm \to \rho^\pm \nu$ with $\rho^\pm \to \pi^\pm \pi^0$ is a natural candidate, where the charged and neutral pion momenta carry information about the $\rho$ polarization and hence the spin of the parent $\tau$. While extending the analysis to events in which one or both taus decay through a $\rho$ could increase the usable signal sample at FCC-ee, the gain in sensitivity would depend on how efficiently and precisely the neutral pions can be reconstructed. Additionally, the three-prong $\tau\to (a_1(1260)\to 3\pi)\nu$ decay potentially allows for more kinematic reconstruction, but its spin-analyzing power is very weak without a full angular analysis of the $a_1\to3\pi$ decay, which comes with more significant theoretical uncertainties~\cite{Tsai:1976,BERNABEU1994168,Bernabeu:1994wh,Bernabeu:2007rr,Bernabeu:2008ii,HAGIWARA1990198,ALEMANY19923,Gogniat:2025eom}. 

Combining spin-summed measurements with additional observables built from the visible $\tau$ decay products -- similar to the moments and their asymmetries discussed in this work --  using various channels would allow further tests of both the strength and the structure of the $B_s\to\tau^+\tau^-$ interaction. In a broader program at FCC-ee, bringing these spin measurements together with studies of other $B$ meson decay modes could help to establish whether new interactions couple preferentially to third-generation leptons and to identify the Lorentz structure of those interactions.

\section*{Acknowledgements}
We thank Jernej Kamenik and Anja Beck for useful discussions. ZP acknowledges funding from the Swiss National Science Foundation through Ambizione grant number PZ00-2\_232797. AS acknowledges the financial support from the Slovenian Research and Innovation Agency (grant No.~J1-50219 and research core funding No.~P1-0035).

\appendix

\section{Mixing conventions}\label{app:mixing}

In this appendix, we fix our conventions and notation for neutral meson mixing parameters and time-dependent evolution of states. We begin by denoting the decay amplitudes of $B_s$ and $\bar B_s$ flavor eigenstates into $\tau^+\tau^-$ as
\begin{equation}\begin{split}
    &\mathcal{A}_{\bar B_s} = \mel{\tau^+\tau^-}{-i\mathcal{H}_{\text{eff}}}{\bar B_s} = \mathcal{A}(P, S) = \mathcal{N}\left(\frac{S}{\beta_\tau}\bar u_{\tau^-}v_{\tau^+} + P\bar u_{\tau^-}\gamma_5 v_{\tau^+}\right)\,,\\[0.5em]
    &\mathcal{A}_{B_s} = \mel{\tau^+\tau^-}{-i\mathcal{H}_{\text{eff}}}{B_s} = -\frac{\mathcal{N}^*}{\mathcal{N}}\mathcal{A}(-P^*,S^*)\,,
\end{split}\end{equation}
where the overall sign in the second line arises from the $C\!P$ phase choice
\begin{equation}
    C\!P\ket{\bar B_s} = -\ket{B_s}\,.
    \label{eq:cp-convention}
\end{equation}
To incorporate time-evolution, we consider the general Hamiltonian
\begin{equation}
    H = M - \frac{i}{2}\Gamma
    \label{eq:general-hamiltonian}
\end{equation}
where $M$ and $\Gamma$ govern the dispersive (mass) and absorptive (decay) evolution of the state. This Hamiltonian is diagonalized by the mass eigenstates
\begin{equation}
    \ket{B_{s,L}} = p\ket{B_s} + q\ket{\bar B_s}\,,\quad
    \ket{B_{s,H}} = p\ket{B_s} - q\ket{\bar B_s}\,,
\end{equation}
where $p$ and $q$ can be given in terms of the elements of the mass and decay matrices in Eq.~\eqref{eq:general-hamiltonian}. With this, we can time-evolve the amplitudes in terms of initially-produced flavor eigenstates
\begin{equation}
    \mathcal{A}_{\bar B_s}(t) = g_+(t)\mathcal{A}_{\bar B_s} + \frac{p}{q}g_-(t)\mathcal{A}_{B_s}\,,\quad
    \mathcal{A}_{B_s}(t) = g_+(t)\mathcal{A}_{B_s} + \frac{q}{p}g_-(t)\mathcal{A}_{\bar B_s}\,,
\end{equation}
where the time-dependent coefficient functions are
\begin{equation}\begin{split}
    &g_+(t) = e^{-iM_s t}e^{-\frac{\Gamma_s t}{2}}\left[\cosh(\frac{\Delta \Gamma_s t}{4})\cos(\frac{\Delta M_s t}{2}) - i\sinh(\frac{\Delta \Gamma_s t}{4})\sin(\frac{\Delta M_s t}{2})\right]\,,\\[0.5em]
    &g_-(t) = e^{-iM_s t}e^{-\frac{\Gamma_s t}{2}}\left[i\cosh(\frac{\Delta \Gamma_s t}{4})\sin(\frac{\Delta M_s t}{2})-\sinh(\frac{\Delta \Gamma_s t}{4})\cos(\frac{\Delta M_s t}{2})\right]\,,
\end{split}\end{equation}
with
\begin{equation}\begin{split}
    &\Delta\Gamma_s = \Gamma_L - \Gamma_H\,,\hspace{0.85cm} \Gamma_s = \frac{\Gamma_H + \Gamma_L}{2}\,\\[0.5em]
    &\Delta M_s = M_H - M_L\,,\quad M_s = \frac{M_H + M_L}{2}\,,
\end{split}\end{equation}
in terms of the mass and decay width of the heavy and light mass eigenstates, $M_{H,L}$ and $\Gamma_{H,L}$, respectively. To further simplify notation, we introduce the following mixing parameters
\begin{equation}
    y_s = \frac{\Delta\Gamma_s}{2\Gamma_s}\,\quad
    x_s = \frac{\Delta M_s}{\Gamma_s}\,.
\end{equation}
In the case of $B_s$ mixing $|M_{12}|\gg |\Gamma_{12}|$, from which one finds $|q/p|=1$~\cite{Fleischer:2002ys}. We allow NP contributions to the meson mixing amplitude by including a complex phase $\phi_s^{\mathrm{NP}}$, so that
\begin{equation}
    \frac{q}{p}\mathcal N^2=-|\mathcal N|^2e^{-i\phi_s^{\mathrm{NP}}}\,,
\end{equation}
where the overall sign arises from the diagonalization of $H$ in terms of $p$ and $q$ and the choice $\Delta M_s>0$.

\bibliographystyle{JHEP}
\bibliography{references}
\end{document}